\documentclass[aps,prd,10pt,twocolumn,superscriptaddress,nofootinbib,floatfix]{revtex4-2}

\usepackage{amsmath}
\usepackage{amssymb}
\usepackage{mathrsfs}
\usepackage{bm}
\usepackage{graphicx}
\usepackage{xcolor}
\usepackage[colorlinks=true,linkcolor=blue!60!black,citecolor=blue!60!black,urlcolor=blue!60!black]{hyperref}

\usepackage{xurl}
\hypersetup{pdftitle={Transmission zeros and matter modes in gravitational-wave scattering by a black hole surrounded by a thin fluid shell},pdfauthor={Jining Tang and Hongsheng Zhang}}
\newcommand{\rme}{\mathrm{e}}
\newcommand{\rmo}{\mathrm{o}}
\newcommand{\cgs}{\mathbf c_{\rm gs}}
\newcommand{\Rc}{\mathcal R}
\newcommand{\Tc}{\mathcal T}
\newcommand{\Htwo}{\mathcal H_2}
\newcommand{\Pell}{\mathcal P_\ell}

\begin{document}

\title{Transmission zeros and matter modes in gravitational-wave scattering\texorpdfstring{\\}{ }by a black hole surrounded by a thin fluid shell}

\author{Jining Tang}
\affiliation{School of Physics and Technology, University of Jinan, 336 West Road of Nan Xinzhuang, Jinan, Shandong 250022, China}
\author{Hongsheng Zhang}
\email[Corresponding author: ]{sps\_zhanghs@ujn.edu.cn}
\affiliation{School of Physics and Technology, University of Jinan, 336 West Road of Nan Xinzhuang, Jinan, Shandong 250022, China}

\date{December 24, 2026}

\begin{abstract}
Gravitational-wave scattering by a Schwarzschild black hole surrounded by a static, self-gravitating barotropic fluid shell probes both geometry and the shell equation of state. We give, to our knowledge, the first general proof that when $dp/d\sigma\geq0$ at equilibrium, each even-parity partial wave with $\ell\geq2$ has exactly one positive frequency of complete reflection, at which the surface density oscillates while no wave reaches the horizon. The junction conditions alone fix this zero, whose frequency rises strictly with the sound speed at fixed geometry and admits a closed-form inverse; along shells sharing the exterior mass and complex quadrupole pole, the zero instead falls with the sound speed, lifting the degeneracy locally. In the light-shell limit one quadratic polynomial in $\omega^2$ governs the zero and the free motion, and its roots have opposite signs, so buckling persists down to the quadrupole even for radially stable shells. For our reference shell of finite mass the quadrupole grows at a rate $\gamma_2\simeq0.177/M_+$. The pole residues for an incident pulse predict both the oscillatory radiation and the growing quadrupole that soon obscures it. For two shells with identical linear response, a single surface stress proportional to the difference in the second derivatives of their pressure laws drives their differing second-order radiation and, being quadratic in the density perturbation, can excite the $\ell=4$ buckling mode even when the pulse suppresses quadrupole growth.
\end{abstract}

\maketitle

\section{Introduction}
\label{sec:intro}

Black hole spectroscopy extracts black hole parameters and tests general relativity from the frequencies and damping times of quasinormal modes~\cite{BertiCardosoStarinets2009QNMReview,Cardoso2019TestingNatureDarkCompactObjectsStatusReport}, and matter surrounding the black hole can bias such measurements~\cite{BarausseCardosoPani2014,Spieksma2024BlackHoleSpectroscopyEnvironmentsDetectabilityPr}. The same coupling, however, also offers a way of probing the matter itself, because the frequency and damping time of a fluid oscillation depend on the pressure law as well as on the amount and distribution of matter. Inferring the pressure law therefore requires separating these effects.

A localized change in the potential far from a black hole can shift its quasinormal frequencies substantially~\cite{JaramilloMacedoSheikh2021,CheungEtAl2022Elephant}, while the early ringdown~\cite{YangEtAl2024SpectralInstability} and the transmission probabilities over the relevant band remain nearly unchanged~\cite{Rosato2024RingdownStabilityGreybodyFactorsStableGravitatio,Oshita2024StabilityBlackHoleGreybodyFactorsRingdownsAgains}, and the extent to which a physical matter distribution can generate such a shift depends on the field equations~\cite{Rocca2026RulingOutMatterInducedBumpsBlackHoleEffectivePot}. Matter also responds to the passing wave and radiates in turn, so relativistic treatments of black holes in matter environments~\cite{Cardoso2021BlackHolesGalaxiesEnvironmentalImpactGravitation,Cardoso2022GravitationalWavesExtremeMassRatioSystemsAstroph,Speeney2024BlackHolesSurroundedGenericMatterDistributionsPo,Zhao2026QuasinormalModesTidalResponsesBlackHolesGenericA} have revealed both gravitational redshifts of black hole modes~\cite{Chen2026QuasinormalModeRedshiftsBlackHolesGalacticHalosR} and signatures of fluid oscillations in dark-matter halos~\cite{Liang2026RingdownSignaturesDehnenDarkMatterHalosFluidMode}.

A self-gravitating fluid shell provides a particularly simple example, since the Israel junction conditions~\cite{Israel1966,Mars2005Hypersurfaces} fix the equilibrium surface density and pressure from the masses on either side and the shell radius while leaving the sound speed free. For thin-shell gravastars, Pani \textit{et al.}~\cite{Pani2009ThinShell} showed that the polar spectrum depends on the equation of state of the shell; for a shell surrounding a Schwarzschild black hole, Laeuger \textit{et al.}~\cite{Laeuger2025ThinShell} identified a weakly damped polar mode in which the shell oscillates and emits gravitational waves, and Hu, Lan, and Guo extended the analysis to radially oscillating shells~\cite{HuLanGuo2026DynamicalShells}.

Scattering at real frequencies supplies an additional probe of the shell~\cite{MatznerRyan1978VacuumBH,HandlerMatzner1980,FuttermanHandlerMatzner1988Scattering,Dolan2008PlaneWaves}. Just above the oscillation frequency of the quadrupole matter mode, Laeuger \textit{et al.} found complete reflection of the incident polar wave [Fig.~8 of Ref.~\cite{Laeuger2025ThinShell}], which they attributed to destructive interference, since radiation from the driven shell cancels the incident disturbance on the horizon side of the shell. In their normalization the incident amplitude $A_{\rm in}$ has a real pole, so the transmission amplitude $1/A_{\rm in}$ vanishes. Total reflection by a spherical mass shell was also studied by Pfister~\cite{Pfister1996TotalReflector}, and we show that for $dp/d\sigma\geq0$ at equilibrium each even-parity partial wave has exactly one such zero, which appears equally in the radiation from a monochromatic source inside the shell. The complex matter pole depends on the radiative boundary conditions at the horizon and at infinity, while the zero depends only on the geometry and on the fluid properties at the shell, and we use this distinction to separate shells with the same oscillation frequency and damping time.

The stability of the shell limits the interpretation of monochromatic scattering, because stability against radial displacements~\cite{BradyLoukoPoisson1991,LoboCrawford2005DynamicShell} does not ensure stability against changes of shape. Nonradial instabilities occur in Newtonian fluid shells~\cite{BicakSchmidt1999FluidShells} and at short angular wavelengths in relativistic membranes under positive tangential pressure~\cite{YangBongaPan2023Membrane}, and Pitre, Schneider, and Poisson found a growing mode at every multipole $\ell\geq2$ they examined for a shell enclosing flat spacetime~\cite{PitreSchneiderPoisson2026ShellPRD}. For a shell surrounding a black hole, we show that the two roots of the local scattering polynomial describe an oscillation and a growing deformation in the light-shell limit. At fixed radius, sound speed and multipole order the damping rate vanishes linearly with the shell mass fraction while the growth rate remains finite, and for a shell of finite mass we use the pole residues to predict how strongly each mode radiates after an incident pulse, which we compare with the waveform evolved to future null infinity.

Even the entire linear response is insensitive to the curvature of the pressure law at equilibrium. At second order, gravitational perturbations themselves source radiation~\cite{GleiserNicasioPricePullin1996,GleiserNicasioPricePullin2000,BrizuelaMartinGarciaTiglio2009,SpiersPoundWardell2024SecondOrderPRD}, quadratic modes~\cite{NakanoIoka2007SecondOrder,LagosHui2023NonlinearRingdown} have been identified in simulations of black hole mergers~\cite{MitmanEtAl2023Nonlinear,CheungEtAl2023Nonlinear} and studied as a function of spin and initial data~\cite{RedondoYuste2024SpinNonlinearities,Bucciotti2024QuadraticQNM,MaYang2024Quadratic,ZhuRipleyPretoriusMaMitman2024}, and fluid oscillations in relativistic stars likewise couple nonlinearly~\cite{Passamonti2005RadialNonradial,Passamonti2006RadialAxial}. For two shells with the same linear response to a given pulse, subtraction cancels the common gravitational and fluid sources, the remaining surface pressure is quadratic in the first-order density perturbation, and we use it to trace how an oscillating quadrupole can excite a growing $\ell=4$ deformation.

Section~\ref{sec:model} gives the perturbation equations and junction conditions. We derive the transmission zero and the light-shell dispersion relation in Sec.~\ref{sec:spectrum}, study the degeneracy between sound speed and geometry in Sec.~\ref{sec:linear}, and calculate the linear and second-order radiation excited by a quadrupole pulse in Sec.~\ref{sec:radiation}. Section~\ref{sec:discussion} gives our conclusions. We use $G=c=1$, signature $(-,+,+,+)$, and time dependence $e^{-i\omega t}$.

\section{Self-gravitating thin shell and its perturbations}
\label{sec:model}

The response of the shell to a gravitational perturbation rests on three ingredients, namely the background geometry across the shell, the equation of state of the surface fluid, and the matching of the metric and fluid perturbations at the shell. We construct these ingredients so that every later result follows from a single linear system, and we keep the equation of state independent of the geometry in order to separate their effects. We divide the section into four subsections. We first fix the geometry and the equilibrium surface density and pressure from the Israel junction conditions, and we introduce the dimensionless parameters $(q,a)$ that label a shell of given exterior mass. We then expand the barotropic pressure about equilibrium up to second order in the density perturbation, which isolates the squared sound speed $s$ and the curvature parameter $s_2$. These first enter at linear and second order, respectively. We next derive the perturbation equations in both parities together with the four even-parity junction conditions and the single odd-parity jump, and we show that the vacuum potentials depend only on the geometry while the equation of state enters through one matching condition. We close with the definitions of the scattering amplitudes, the free-mode condition, and the radiative observables at future null infinity.

\subsection{Geometry and equilibrium of the shell}

A static, spherical, infinitely thin shell at areal radius $R>2M_+$ separates an interior Schwarzschild region $\mathscr M_-$ of mass $M_->0$ from an exterior region $\mathscr M_+$ of mass $M_+>M_-$. The exterior Schwarzschild time $t$ continues across the shell:
\begin{equation}
\begin{gathered}
ds^2=-\frac{f_\pm(r)}{\alpha_\pm^2}\,dt^2+\frac{dr^2}{f_\pm(r)}+r^2d\Omega^2,
\\ f_\pm(r)=1-\frac{2M_\pm}{r}.
\end{gathered}
\label{eq:metric}
\end{equation}
Continuity of the induced metric requires the two Schwarzschild clocks to assign the same proper time $\tau$ to a static observer at $R$. With $t$ normalized at infinity, this gives
\begin{equation}
\alpha_+=1,\qquad
\alpha_-=\alpha=\sqrt{\frac{f_-(R)}{f_+(R)}}>1 .
\label{eq:clock}
\end{equation}
The standard Schwarzschild time in the interior is $t_-=t/\alpha$, whereas $d\tau=\sqrt{f_+(R)}\,dt$ on the shell. The same phase $e^{-i\omega t}$ therefore corresponds to the frequencies
\begin{equation}
\omega_-=\alpha\omega,\qquad
\omega_{\rm shell}=\frac{\omega}{\sqrt{f_+(R)}}
\label{eq:frequencies}
\end{equation}
in interior Schwarzschild time and shell proper time, respectively. Unless noted otherwise for published comparisons, we quote mode frequencies, damping rates, and growth rates in exterior time $t$ and mass unit $M_+$.

The shell carries a perfect fluid with surface stress
\begin{equation}
S_{ij}=(\sigma+p)u_i u_j+p\gamma_{ij},
\label{eq:surface-stress}
\end{equation}
where $\gamma_{ij}$ is the induced metric, $u^i$ the fluid three-velocity, $\sigma$ the surface energy density, and $p$ the tangential pressure. Indices $i,j$ refer to the shell worldtube; $\sigma$ and $p$ have the dimension of inverse length.

We take the unit normal $n^\mu$ to point toward increasing $r$ and define the jump by $[X]=X_+-X_-$. With $e_i^\mu$ tangent to the shell worldtube and $S=\gamma^{ij}S_{ij}$, our extrinsic-curvature convention and Israel's conditions~\cite{Israel1966} are
\begin{equation}
\begin{aligned}
\mathcal K_{ij}&=-e_i^\mu e_j^\nu\nabla_\mu n_\nu,\\
[\gamma_{ij}]&=0,\\
[\mathcal K_{ij}]&=8\pi\left(S_{ij}-\tfrac12\gamma_{ij}S\right).
\end{aligned}
\label{eq:Israel}
\end{equation}
At equilibrium, with $\beta_\pm=\sqrt{f_\pm(R)}$, they give
\begin{equation}
\sigma_0=\frac{\beta_- -\beta_+}{4\pi R},\qquad
\frac{p_0}{\sigma_0}=\frac14\left(\frac{1}{\beta_+\beta_-}-1\right).
\label{eq:Sigma0p0}
\end{equation}
Thus $0<\beta_+<\beta_-<1$ implies $\sigma_0>0$ and $p_0>0$, and the proper mass $4\pi R^2\sigma_0$ differs from the mass difference $M_+-M_-$. At fixed exterior mass we specify the geometry by
\begin{equation}
q=\frac{M_+-M_-}{M_+},\qquad a=\frac{R}{M_+}.
\label{eq:shell-geometry}
\end{equation}
Our reference shell has $(q,a)=(1/3,4)$, or $M_+-M_-=M_-/2$ and $R=6M_-$ in the notation of Ref.~\cite{Laeuger2025ThinShell}, with $\alpha=2/\sqrt3$ and $p_0/\sigma_0=(\sqrt3-1)/4$.

\subsection{Equation of state}

The equilibrium fixes a point on the barotropic equation of state $p(\sigma)$. We denote the squared tangential sound speed by $s\equiv c_s^2=p'(\sigma_0)$ and the dimensionless second derivative by $s_2=\sigma_0p''(\sigma_0)$. Then
\begin{equation}
p(\sigma)=p_0+s(\sigma-\sigma_0)+\frac{s_2}{2\sigma_0}(\sigma-\sigma_0)^2+\cdots.
\label{eq:EOS}
\end{equation}
Expanding the metric and the fluid variables in powers of $\varepsilon$ without factorials, as in $\sigma=\sigma_0+\varepsilon\sigma^{(1)}+\varepsilon^2\sigma^{(2)}+\cdots$, we obtain
\begin{equation}
p^{(1)}=s\sigma^{(1)},\qquad
p^{(2)}=s\sigma^{(2)}+\frac{s_2}{2\sigma_0}\big(\sigma^{(1)}\big)^2.
\label{eq:EOSorders}
\end{equation}
The coefficients $s$ and $s_2$ are independent in general. As an illustration, a polytrope $p=p_0(\sigma/\sigma_0)^{\Gamma_{\rm p}}$ with the same slope at equilibrium has $\Gamma_{\rm p}=s\sigma_0/p_0$ and $s_2=(\Gamma_{\rm p}-1)s$, which for the reference shell at $s=0.36$ gives $s_2\simeq0.348$.

\subsection{Gravitational perturbations and matter coupling}
\label{subsec:junction}

On either side of the shell the spacetime is vacuum, and for each spherical harmonic with $\ell\geq2$ we use the gauge-invariant Zerilli--Moncrief function for even parity ($P=\rme$) and the Cunningham--Price--Moncrief function for odd parity ($P=\rmo$), in the Martel--Poisson normalization~\cite{ReggeWheeler1957,Zerilli1970Potential,Moncrief1974Exterior,CunninghamPriceMoncrief1978,GerlachSengupta1979,MartelPoisson2005,NagarRezzolla2005}, whose definitions and vacuum potentials we collect in Appendix~\ref{app:junction}.

To follow a wave across the shell in the common time $t$, we introduce a continuous tortoise coordinate,
\begin{equation}
\frac{dr_*}{dr}=\frac{\alpha_\pm}{f_\pm},\qquad
r_*^+=r+2M_+\ln\left(\frac{r}{2M_+}-1\right).
\label{eq:tortoise}
\end{equation}
Inside, $r_*$ is $\alpha$ times the standard interior Schwarzschild tortoise coordinate plus a constant fixed by continuity at $R$. The linear master equation then takes the same form in both regions,
\begin{equation}
\begin{gathered}
\left[-\partial_t^2+\partial_{r_*}^2-V_\ell^{P,\mathrm{eff}}\right]\Psi^P_{\ell m}=0,\\
V_\ell^{P,\mathrm{eff}}=\alpha_\pm^{-2} V^P_\ell(r;M_\pm).
\end{gathered}
\label{eq:wave}
\end{equation}
At fixed geometry neither potential depends on the equation of state; material sensitivity enters only through the matching conditions at $r=R$.

We begin with even parity, in which the perturbation can displace the shell and compress the fluid. Let $\chi$ be the proper normal displacement of the shell and $\delta\sigma$ the perturbation of its surface density. Suppressing $Y_{\ell m}e^{-i\omega t}$ and using primes on the metric amplitudes for $\partial_r$, the nonzero even metric amplitudes in Regge--Wheeler gauge on either side are
\begin{equation}
\begin{aligned}
h_{tt}&=FH,\qquad h_{tr}=H_1,\qquad h_{rr}=H/f,\\
h_{AB}&=r^2 K\,\Omega_{AB},\qquad F=f/\alpha_\pm^2 ,
\end{aligned}
\label{eq:rwmetric}
\end{equation}
where $\Omega_{AB}$ is the unit-sphere metric, $f=f_\pm$, $H_0=H_2=H$ by the vacuum equations, and $H_1$ refers to the common time $t$.

Linearizing Eq.~\eqref{eq:Israel} across the displaced shell gives four conditions in the even sector~\cite{Pani2009ThinShell,Laeuger2025ThinShell},
\begin{subequations}\label{eq:evenrows}
\begin{gather}
{[K]}=8\pi\sigma_0\chi,\label{eq:rowK}\\
{[H]}=8\pi(\sigma_0+2p_0)\chi,\label{eq:rowH}\\
\left[\sqrt f\left(\frac{H}{R}-K'\right)\right]+\Delta E\,\chi
=8\pi\,\delta\sigma,\label{eq:rowdensity}\\
\begin{split}
\left[\sqrt f\left(K'-H'-\frac{2i\omega H_1}{F}-gH\right)\right]&\\
{}+\Delta\mathcal D\,\chi&=16\pi\,\delta p .
\end{split}\label{eq:rowpressure}
\end{gather}
\end{subequations}
Here $\Delta E=[E]$ and $\Delta\mathcal D=[\mathcal D]$ are exterior minus interior values at $R$ of
\begin{equation}
\begin{aligned}
g&=\frac1r+\frac{f'}{2f},\qquad E=\frac{2}{r^2}-\frac{6M}{r^3},\\
\mathcal D&=-\frac{2}{r^2}+\frac{2M}{r^3}-\frac{2M^2}{r^4f},
\qquad M=M_\pm .
\end{aligned}
\label{eq:rowgeometry}
\end{equation}
Equations~\eqref{eq:rowK} and \eqref{eq:rowH} express continuity of the induced metric across the displaced surface, Eq.~\eqref{eq:rowdensity} determines $\delta\sigma$, and Eq.~\eqref{eq:rowpressure} closes through the linear pressure law,
\begin{equation}
\delta p=s\,\delta\sigma .
\label{eq:linearpressure}
\end{equation}
Only this last step involves the slope of the pressure law. Appendix~\ref{app:junction} gives the vacuum reconstruction and the displacement coefficients.

We next turn to odd parity, in which the perturbation shears the shell without compressing it. For $\omega\ne0$ the axial Euler equation sets the covariant axial fluid velocity perturbation $\delta u_A$ to zero, and the matching conditions reduce to
\begin{equation}
\begin{gathered}
{[\Psi^\rmo]}=0,\qquad [\partial_{r_*}\Psi^\rmo]=J^\rmo\Psi^\rmo,\\
J^\rmo=\frac{f_+(R)(\alpha-1)}{R}.
\end{gathered}
\label{eq:oddjump}
\end{equation}
Odd-parity gravitational waves scatter from the shell, but both their bulk potential jump and derivative jump $J^\rmo$ depend solely on $(M_-,M_+,R)$. They therefore constrain changes in geometry without responding directly to $s$ or $s_2$.

\subsection{Free modes, scattering, and radiative observables}
\label{subsec:observables}

For a wave incident from infinity, the exterior field is a superposition of incident and reflected waves while the interior field is purely ingoing at the horizon, and for either parity we normalize the corresponding solutions of Eq.~\eqref{eq:wave} by
\begin{equation}
\begin{aligned}
\Psi_{\rm in}/M_+ &\sim e^{-i\omega r_*} && (r_*\to+\infty),\\
\Psi_{\rm out}/M_+ &\sim e^{i\omega r_*} && (r_*\to+\infty),\\
\Psi_{\rm H}/M_+ &\sim e^{-i\omega r_*} && (r_*\to-\infty).
\end{aligned}
\label{eq:basiswaves}
\end{equation}
For unit incident amplitude, the scattering solution reads
\begin{equation}
\Psi_+=\Psi_{\rm in}+\Rc\,\Psi_{\rm out},\qquad
\Psi_-=\Tc\,\Psi_{\rm H},
\label{eq:scatteringfields}
\end{equation}
where $\Rc$ and $\Tc$ are the reflection and transmission amplitudes.

In the even sector, matching at $r=R$ determines $\Rc$ and $\Tc$ together with the shell displacement $\chi$ and density perturbation $\delta\sigma$. For each basis solution $j\in\{\mathrm{in},\mathrm{out},\mathrm H\}$, the metric terms in the last two junction conditions are
\begin{equation*}
\begin{aligned}
U_{3j}&=\sqrt f\left(\frac{H_j}{R}-K'_j\right),\\
U_{4j}&=\sqrt f\left(K'_j-H'_j-\frac{2i\omega}{F}H_{1j}-gH_j\right),
\end{aligned}
\end{equation*}
evaluated at $R^+$ for $j=\mathrm{in},\mathrm{out}$ and at $R^-$ for $j=\mathrm H$. Let $\mathbf u_j=(K_j,H_j,U_{3j},U_{4j})^{\mathsf T}$. Equations~\eqref{eq:evenrows} become
\begin{equation}
\begin{gathered}
\mathsf M\mathbf X=\mathbf b,\qquad
\mathbf X=(\Rc,\Tc,\chi,\delta\sigma)^{\mathsf T},\quad \mathbf b=-\mathbf u_{\rm in},\\
\mathsf M=\begin{pmatrix}
K_{\rm out}&-K_{\rm H}&-8\pi\sigma_0&0\\
H_{\rm out}&-H_{\rm H}&-8\pi(\sigma_0+2p_0)&0\\
U_{3\,{\rm out}}&-U_{3\,{\rm H}}&\Delta E&-8\pi\\
U_{4\,{\rm out}}&-U_{4\,{\rm H}}&\Delta\mathcal D&-16\pi s
\end{pmatrix}.
\end{gathered}
\label{eq:evensystem}
\end{equation}
Only $M_{44}$ depends on $s$. Thus at fixed geometry and frequency, Cramer's rule gives
\begin{equation}
\Rc^\rme_\ell(s)=\frac{a_0+a_1s}{b_0+b_1s},
\label{eq:reflection-eos}
\end{equation}
where $a_i,b_i$ are independent of $s$. The transmission amplitude and both fluid variables have the same denominator $\det\mathsf M$.

The incident amplitude $\mathcal A_{\rm in}$ is unity in Eq.~\eqref{eq:scatteringfields}. Free modes have $\mathcal A_{\rm in}=0$ and $\mathbf X\ne\mathbf 0$:
\begin{equation}
\mathbf b=-\mathcal A_{\rm in}\mathbf u_{\rm in}=\mathbf 0,\quad
\mathsf M\mathbf X=\mathbf 0,\quad
\det\mathsf M(\omega,s)=0 .
\label{eq:freeeven}
\end{equation}
The first two components of $\mathbf X$ are now the outgoing amplitude at infinity and the ingoing amplitude at the horizon, with no prescribed overall normalization. With our $e^{-i\omega t}$ convention, modes with $\operatorname{Im}\omega<0$ decay, whereas a purely imaginary frequency $\omega_{{\rm g},\ell}=i\gamma_\ell$ with $\gamma_\ell>0$ gives exponential growth at rate $\gamma_\ell$.

A simple zero of $\det\mathsf M$ gives a pole in each response whose numerator is nonzero there. A nearby pole can give rise to a resonance in the forced response at real $\omega$; interference with the background can shift the peak away from the real part of the pole. For $\omega>0$, flux conservation and our convention for the partial-wave scattering matrix give~\cite{Dolan2008LongWavelength}
\begin{equation}
|\Rc^P_\ell|^2+|\Tc^P_\ell|^2=1,\qquad
S^P_\ell=(-1)^{\ell+1}\Rc^P_\ell .
\label{eq:fluxS}
\end{equation}

For an incident wave packet, we describe the radiation reaching future null infinity in terms of the retarded time $u=t-r_*$. The leading strain at large $r$ is
\begin{equation}
h_+-ih_\times=\frac1r\sum_{n,\ell,m}\varepsilon^n\mathcal H^{(n)}_{\ell m}(u)\,{}_{-2}Y_{\ell m}.
\end{equation}
At first order the outgoing master functions give
\begin{equation}
\begin{gathered}
\mathcal H^{(1)}_{\ell m}=\tfrac12\sqrt{\mathcal N_\ell}\big(\Psi^{\rme,\infty}_{\ell m}-i\Psi^{\rmo,\infty}_{\ell m}\big),\\
\mathcal N_\ell=(\ell-1)\ell(\ell+1)(\ell+2),
\end{gathered}
\label{eq:radiative-modes}
\end{equation}
where $\Psi^P_{\ell m}$ and $\mathcal H^{(n)}_{\ell m}$ have dimensions of length. The Bondi news $N^{(n)}_{\ell m}=\partial_u\mathcal H^{(n)}_{\ell m}$ determines the radiated energy flux~\cite{MadlerWinicour2016BondiSachs}. Quadratic Bondi-frame transformation terms enter $\mathcal H^{(2)}_{\ell m}$ at second order, but cancel when comparing shells with identical first-order fields in Sec.~\ref{subsec:mechanism}.

\section{Transmission zeros and matter modes}
\label{sec:spectrum}

Complete reflection means that the wave vanishes everywhere between the shell and the horizon. In odd parity Eq.~\eqref{eq:oddjump} would then set both the exterior master function and its derivative to zero at $R$, in contradiction with the incident wave, whereas in even parity the displacement and compression of the shell allow a nonzero exterior field to match a vanishing interior field. We determine the frequency at which this matching is possible, relate it to the free motion of the fluid, and then follow both branches of the dispersion relation from the light-shell limit to a shell of finite mass. The section has three subsections. We first reduce the transmission amplitude to a local determinant, prove that each even partial wave with $\ell\geq2$ has exactly one zero at positive frequency, and invert the zero condition for the sound speed. We next take the light-shell limit, in which the same quadratic polynomial governs the transmission zero and the two free modes, one oscillating and one growing at every multipole down to $\ell=2$. We close with a shell of finite mass, where we compute the damping and growth rates of the quadrupole, compare them with the radial stability boundary, and explain the short-wavelength buckling mechanism.

\subsection{A unique frequency of complete reflection}
\label{subsec:zero}

For $0<M_-<M_+$, $R>2M_+$, and $s\geq0$, we show that $\Tc^\rme_\ell$ has precisely one simple zero at positive real frequency for each $\ell\geq2$. To see why the shell alone fixes this frequency, we first isolate the dependence of the transmission amplitude on the vacuum wave solutions.

Let $\mathsf M_{\Tc}$ be $\mathsf M$ with its second column replaced by $\mathbf b$ in Eq.~\eqref{eq:evensystem}. This replacement removes the horizon solution. With the interior perturbation set to zero, the four junction conditions form a homogeneous system for $(Z_+,Z'_+,\chi,\delta\sigma)$ at $R$, where $Z=\Psi^\rme$. Denote its matrix by $\mathsf A_{\rm loc}$. Since the two exterior columns of $\mathsf M_{\Tc}$ are evaluated on the outgoing and the negative of the incoming solution, we obtain
\begin{equation}
\Tc^\rme_\ell=\frac{\det\mathsf M_{\Tc}}{\det\mathsf M}
=-W_r[Z_{\rm out},Z_{\rm in}]\,
\frac{\det\mathsf A_{\rm loc}}{\det\mathsf M}.
\label{eq:Tzero}
\end{equation}
Here $W_r[Z_1,Z_2]=Z_1Z'_2-Z'_1Z_2$ at $R^+$ equals $-2i\omega M_+^2/f_+(R)$ by Eq.~\eqref{eq:basiswaves}. All dependence of the numerator on the exterior wave solutions has factored out.

It is convenient to measure frequency in the proper time of the shell. Put
\begin{equation}
\begin{gathered}
y=(R\omega/\beta_+)^2,\qquad L_\ell=\ell(\ell+1),\\
0<\beta_+<\beta_-<1,\qquad \rho=\beta_+\beta_-,\\
d=1+3\rho>0,\qquad b_\pm=\frac{1-\beta_\pm^2}{4\beta_\pm^2}>0,\\
e_\ell=\frac{(L_\ell-2)(1-\rho)+3(1-\beta_+^2)(1-\beta_-^2)}{4\rho}>0.
\end{gathered}
\label{eq:zero-coeff}
\end{equation}
After using the vacuum field equations, $\mathsf A_{\rm loc}$ is real and affine in $y$. In particular, $H_1$ in Eq.~\eqref{eq:rowpressure} already contains a factor $-i\omega$. We find (Appendix~\ref{app:det})
\begin{equation}
R^3\det\mathsf A_{\rm loc}
=-16\pi\beta_+(\beta_- -\beta_+)\,\Pell(y;s),
\label{eq:local-det}
\end{equation}
where
\begin{equation}
\begin{aligned}
\Pell(y;s)={}&y^2+[d(b_++b_-)+e_\ell]y-L_\ell d\, b_+b_-\\
&{}-s\big[(L_\ell+d)y+L_\ell e_\ell\big].
\end{aligned}
\label{eq:local-polynomial}
\end{equation}
The constant term is strictly negative, including at $s=0$. Thus the two roots $y_-<0<y_+$ are real and simple.

It remains to show that the denominator of Eq.~\eqref{eq:Tzero} is nonzero, in particular at $y_+$. Eliminating $\chi$ and $\delta\sigma$ leaves two matching conditions that conserve the radial current for $\Pell\ne0$ (Appendix~\ref{app:current}). At $\Pell=0$ the two sides of the matching equation have distinct one-dimensional ranges, forcing the current to vanish at both faces of the shell. In either case there is no nontrivial solution outgoing at infinity and ingoing at the horizon for real $\omega>0$. Hence $\det\mathsf M\ne0$, and the unique zero is at
\begin{equation}
\omega_{\rm z}=\frac{\beta_+}{R}\sqrt{y_+}.
\label{eq:omega-z}
\end{equation}
The amplitude vanishes linearly and the transmitted flux quadratically in $\omega-\omega_{\rm z}$, while propagating the exterior data from the shell to infinity determines the phase of the reflected wave, so the frequency at which all the incident flux is reflected follows from the junction conditions alone.

For known geometry the zero determines the squared sound speed directly. Writing $y_{\rm z}=(R\omega_{\rm z}/\beta_+)^2$, we obtain
\begin{equation}
s=\frac{\Pell(y_{\rm z};0)}
{(L_\ell+d)y_{\rm z}+L_\ell e_\ell}.
\label{eq:inversion}
\end{equation}
The denominator is positive and $\partial_y\Pell(y_+;s)=y_+-y_->0$. It follows that $d y_+/ds>0$ at fixed $(q,a)$. The frequency of complete reflection thus increases strictly with the sound speed even though neither vacuum potential changes.

The surface density must oscillate even at complete reflection. At fixed geometry and incident wave, write $\Delta X=X(s)-X(s')$ for two slopes $s\ne s'$. Subtracting Eq.~\eqref{eq:linearpressure} gives
\begin{equation*}
\Delta\delta p=s'\Delta\delta\sigma+(s-s')\delta\sigma(s).
\end{equation*}
The incident waves cancel, so the only source for the difference field is the extra surface pressure $(s-s')\delta\sigma(s)$ acting on the reference shell of slope $s'$.

At $\omega_{\rm z}(s)$ the reference shell still transmits since $\omega_{\rm z}(s')\ne\omega_{\rm z}(s)$, and the inward wave driven by the extra pressure cancels this transmitted wave exactly. If $\delta\sigma(s)$ vanished, the difference field would solve the homogeneous problem and would vanish as well. The pressure source also radiates to infinity, and by Eq.~\eqref{eq:fluxS}, $|\Rc^\rme_\ell(s')|<1$ whereas $|\Rc^\rme_\ell(s)|=1$. Although the split into two interfering waves depends on $s'$, the cancellation requires $\delta\sigma(s)\ne0$ for any choice of reference shell.

The same zero governs radiation traveling in the opposite direction, so we consider a monochromatic source with compact radial support between the horizon and the shell and no direct forcing of the shell. Write $x=r_*$ and $x_{\rm s}=r_*(R)$. For one even-parity multipole add $F_-(\omega,x)e^{-i\omega t}$ to the right-hand side of Eq.~\eqref{eq:wave}, with $\omega>0$. The radial solution $Z_{\rm src}$ is ingoing at the horizon and equals $A_\infty\Psi_{\rm out}$ throughout the exterior.

As in the radial infall problem~\cite{Laeuger2025ThinShell}, a Wronskian separates the source from the response of the shell. Let $Z_{\rm sc}$ be the unit-incident solution~\eqref{eq:scatteringfields}. Then \mbox{$W_x=Z_{\rm sc}\partial_x Z_{\rm src}-Z_{\rm src}\partial_x Z_{\rm sc}$} is continuous across the shell (Appendix~\ref{app:current}) and obeys $\partial_xW_x=Z_{\rm sc}F_-$ inside. It vanishes at the horizon and equals $2i\omega M_+^2 A_\infty$ at infinity by Eq.~\eqref{eq:basiswaves}. Integrating from the horizon to infinity gives
\begin{equation*}
A_\infty(\omega)=\frac{\Tc^\rme_\ell(\omega)}{2i\omega M_+^2}
\int_{-\infty}^{x_{\rm s}}\!\Psi_{\rm H}(\omega,x) F_-(\omega,x)\,dx .
\end{equation*}
Thus at $\omega_{\rm z}$ no radiation in this partial wave reaches infinity, whatever the radial profile of the source. The source integral can introduce additional zeros or raise the order of the zero at $\omega_{\rm z}$.

\subsection{The two roots in the light-shell limit}
\label{subsec:light}

At complete reflection no wave reaches the horizon. In free oscillation no wave is incident from infinity. Despite these different boundary conditions, the two frequencies approach a common limit as $q\to0^+$ at fixed $(a,s,\ell)$. As the two geometries approach the same Schwarzschild spacetime, the free-mode determinant divided by $\beta_- -\beta_+$ factors into a vacuum Wronskian and $\Pell$ evaluated at $\beta_-=\beta_+$, up to a nonzero prefactor. The Wronskian is nonzero at both matter frequencies considered below (Appendix~\ref{app:lightdet}).

Let $f_{\rm s}=1-2/a$ and $w=M_+\omega$. In this limit $y=a^2w^2/f_{\rm s}$, and the mode equation becomes
\begin{equation}
\begin{aligned}
0&=\left.\Pell(y;s)\right|_{\beta_-=\beta_+}
    =y^2+\mathcal B_\ell y-\mathcal C_\ell,\\
\mathcal C_\ell&=\frac{L_\ell}{2(a-2)^2}
\left[\frac{2a-3}{a}
 +s(a-2)\left(L_\ell-2+\frac6a\right)\right],
\end{aligned}
\label{eq:light-sign}
\end{equation}
where $\mathcal B_\ell$ is the coefficient of $y$ in Eq.~\eqref{eq:local-polynomial} at $\beta_-=\beta_+$. The roots agree with Eq.~(C1) of Ref.~\cite{Laeuger2025ThinShell}, where the positive root was identified numerically. Since $\mathcal C_\ell>0$ for all $a>2$ and $\ell\geq2$, the negative root gives a growing mode at $w=i\bar\gamma_\ell$ in addition to the oscillation at $w=\bar w_\ell$, where
\begin{equation}
\bar w_\ell=\frac{\sqrt{f_{\rm s} y_+}}{a},\qquad
\bar\gamma_\ell=\frac{\sqrt{-f_{\rm s} y_-}}{a}.
\label{eq:light-roots}
\end{equation}
Thus the positive root fixes both the limiting frequency of complete reflection and the limiting oscillation frequency. The negative root implies an instability down to the quadrupole, with no short-wavelength or large-radius approximation. At finite $q$ the local polynomial still fixes the zero, but both free frequencies must be found from Eq.~\eqref{eq:freeeven}.

\begin{figure*}[!t]
\centering
\includegraphics[width=\textwidth]{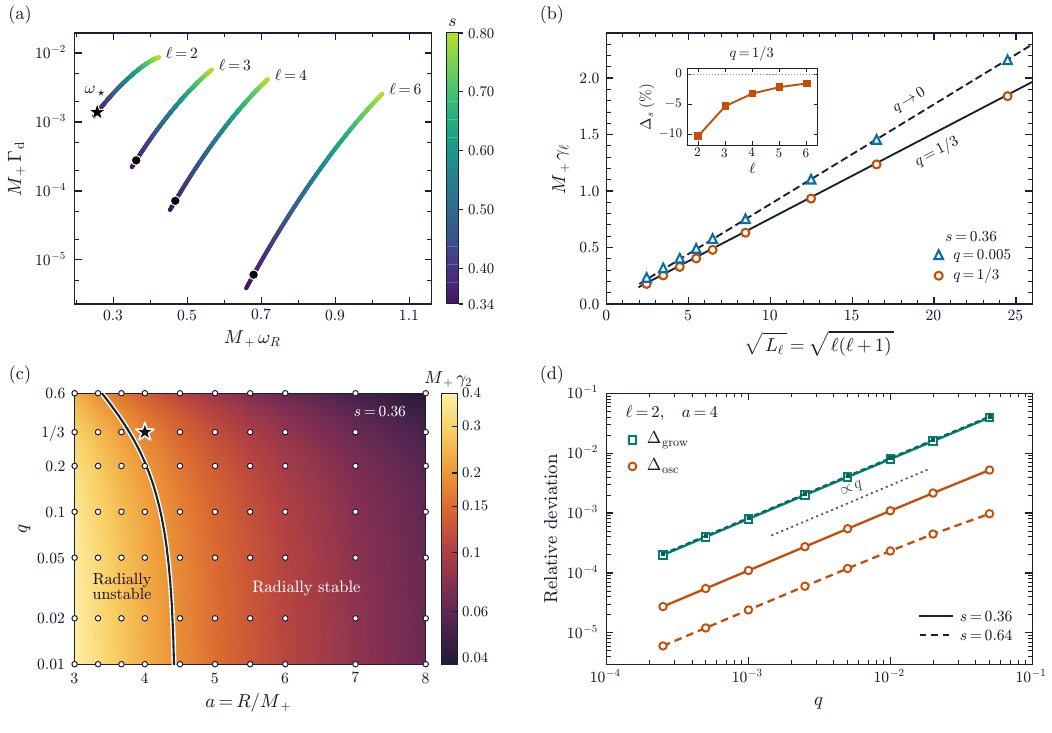}
\caption{Spectrum and stability of the shell.
(a)~Even-parity matter poles at $(q,a)=(1/3,4)$, colored by $s$ over $0.34\leq s\leq0.80$. At $s=0.36$, the star marks the quadrupole pole $\omega_\star$ and black circles the $\ell=3,4,6$ poles.
(b)~Growth rates for $a=4$, $s=0.36$, and $q=1/3$ (circles) or $0.005$ (triangles). The solid and dashed curves give the short-wavelength approximation~\eqref{eq:principal} at $q=1/3$ and in the light-shell limit. The inset gives $\Delta_s=\gamma_\ell(0.64)/\gamma_\ell(0.36)-1$ in percent at $q=1/3$.
(c)~Quadrupole growth rate at $s=0.36$, interpolated between the white circles. The star marks the reference shell and the curve the radial stability boundary~\eqref{eq:radial}.
(d)~Approach to the light-shell limit at $\ell=2$, $a=4$. We plot $\Delta_{\rm osc}=|M_+\omega_R/\bar w_2-1|$ and $\Delta_{\rm grow}=|M_+\gamma_2/\bar\gamma_2-1|$ for $s=0.36$ (solid) and $0.64$ (dashed). The growth curves nearly coincide. The dotted line is proportional to $q$.}
\label{fig:spectrum}
\end{figure*}

The oscillation period and the growth time remain finite because the surface density and pressure vanish together, with $p_0/\sigma_0\to1/[2(a-2)]$ [Eq.~\eqref{eq:light-stresses}]. The coupled equations for the normal and tangential displacements of the fluid on the limiting Schwarzschild background [Eq.~\eqref{eq:light-normal}] give exactly the dispersion relation~\eqref{eq:light-sign}. The growing mode requires a nonzero normal displacement, so buckling persists even as the gravitational field produced by the perturbation vanishes.

Radiative damping weakens as the shell becomes lighter. At fixed fractional density perturbation and displacement, the mechanical energy of the fluid and the perturbed surface stress are $O(q)$. The radiated amplitude is then $O(q)$ and the power is $O(q^2)$. At the pole $w_{\rm d}=M_+(\omega_R-i\Gamma_{\rm d})$ we find (Appendix~\ref{app:lightdet})
\begin{equation}
\begin{aligned}
 M_+\Gamma_{\rm d}&=\lambda_\ell q+O(q^2), & \lambda_\ell&>0,\\
 \operatorname*{Res}_{w=w_{\rm d}}\Rc^\rme_\ell
 &=r_\ell q+O(q^2), & r_\ell&\ne0 .
\end{aligned}
\label{eq:light-decoupling}
\end{equation}
Both coefficients depend on $a$ and $s$. Within one damping width of the oscillation frequency, $w-w_{\rm d}$ and the residue both scale as $q$. The pole contribution to reflection thus remains of order unity as the resonance narrows.

The transmission zero makes the nonuniformity of this limit explicit. At fixed $w>0$ away from $\bar w_\ell$ the scattering amplitudes approach their Schwarzschild values. The transmission zero $w_{\rm z}(q)\equiv M_+\omega_{\rm z}(q)$ approaches $\bar w_\ell$, yet the transmitted flux at $w_{\rm z}(q)$ vanishes for every $q>0$. At $q=0$ the shell is absent and the prefactor in Eq.~\eqref{eq:local-det} vanishes. The vacuum black hole transmits at $\bar w_\ell$, since a vanishing horizon amplitude would force the ingoing solution to vanish everywhere.

\subsection{Oscillation and buckling at finite shell mass}
\label{subsec:growth}

An incident even-parity wave deforms the shell and redistributes its surface mass. For $s>0$ the resulting pressure gradients oppose the compression. In free oscillation the changing mass multipole of the shell radiates gravitational waves both to infinity and into the black hole. This loss of energy damps the oscillation. The corresponding pole of the even-parity response lies at $\omega_{\rm d}=\omega_R-i\Gamma_{\rm d}$, with $\Gamma_{\rm d}>0$. For $(q,a)=(1/3,4)$ and $s=0.36$, the quadrupole mode has frequency
\begin{equation}
M_+\omega_\star=0.256008-0.001380\,i .
\label{eq:wstar}
\end{equation}
For the same shell $M_+\omega_{\rm z}=0.26747$, so that $\omega_{\rm z}-\omega_R\simeq8.3\Gamma_{\rm d}$. Using $\omega_R$ in place of $\omega_{\rm z}$ in Eq.~\eqref{eq:inversion} would give $s\simeq0.334$ instead of $0.36$. At fixed geometry, increasing $s$ strengthens the pressure response to a given compression and raises the oscillation frequency [Fig.~\ref{fig:spectrum}(a)].

The damping rate provides a second constraint on the shell. For weak damping the cycle-averaged mode energy decays at the fractional rate $2\Gamma_{\rm d}$. For the three distant shells in Table~I of Ref.~\cite{Laeuger2025ThinShell}, we recover the oscillation frequencies to within $0.063\%$ but find damping rates smaller by factors of $32$--$37$. Appendix~\ref{app:comparison} compares these rates with real-frequency resonance widths and the Newtonian quadrupole estimate.

Weak damping of one mode does not imply stability of the shell. To distinguish changes of radius from changes of shape, consider first a spherically symmetric displacement. At fixed $M_\pm$ and for a given pressure law, the radius obeys $\dot R^2+V(R)=0$, where the dot denotes differentiation with respect to shell proper time $\tau$~\cite{BradyLoukoPoisson1991,LoboCrawford2005DynamicShell}. Near equilibrium the displacement satisfies $\delta\ddot R+\tfrac12 V''(R)\delta R=0$. The sign of $V''$ determines whether the shell oscillates about its equilibrium radius:
\begin{equation}
\begin{aligned}
V''(R)&=\frac{2(1+3\beta_-\beta_+)}{R^2}(s-s_{\mathrm{crit}}),\\
s_{\mathrm{crit}}&=\frac{\beta_-^2+\beta_+^2+\beta_-\beta_+-3(\beta_-\beta_+)^3}{4(\beta_-\beta_+)^2(1+3\beta_-\beta_+)}.
\end{aligned}
\label{eq:radial}
\end{equation}
For the reference geometry $s_{\mathrm{crit}}\simeq0.320$, so the shell at $s=0.36$ is radially stable. Nevertheless, Eq.~\eqref{eq:freeeven} also has a purely imaginary quadrupole root $M_+\omega=iM_+\gamma_2\simeq0.17702i$. The three time scales in exterior time are
\begin{equation}
\begin{aligned}
\tau_{\rm grow}&=\gamma_2^{-1}\simeq5.65M_+,\\
T_{\rm osc}&=2\pi/\omega_R\simeq24.54M_+,\\
\tau_{\rm damp}&=\Gamma_{\rm d}^{-1}\simeq724.5M_+ .
\end{aligned}
\label{eq:mode-times}
\end{equation}
In one period the oscillation loses only $3.3\%$ of its amplitude, while the growing mode, if excited, increases by a factor of about $77$.

\begin{figure*}[!t]
\centering
\includegraphics[width=\textwidth]{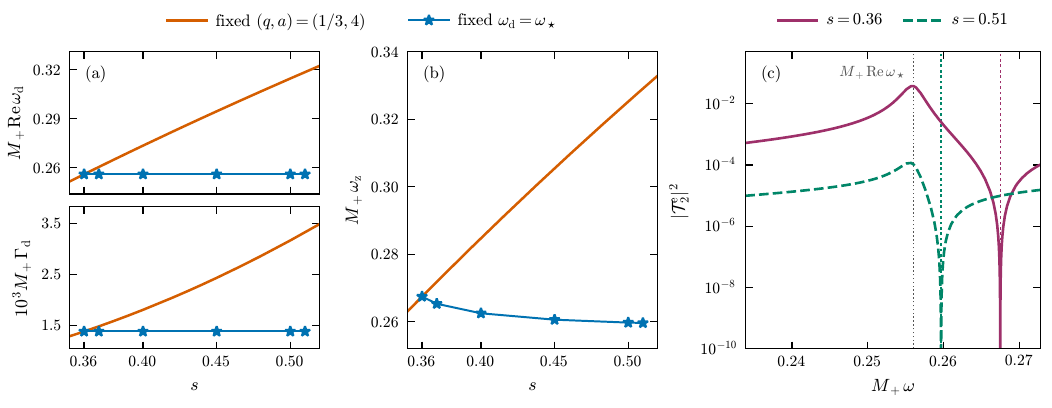}
\caption{Quadrupole scattering at fixed exterior mass. Panels (a) and (b) compare the reference geometry $(q,a)=(1/3,4)$ (orange curves) with the six shells sharing the complex pole $\omega_\star$ (blue stars, Table~\ref{tab:family}). (a)~Oscillation frequency and damping rate. (b)~Frequency of complete reflection from Eq.~\eqref{eq:local-polynomial}. The two sequences shift in opposite directions as $s$ increases. (c)~Transmission probabilities for the first ($s=0.36$, solid magenta) and last ($s=0.51$, dashed teal) shells in the table. The colored vertical lines mark their respective transmission zeros and the gray dotted line their common oscillation frequency.}
\label{fig:equalpole}
\end{figure*}

The two roles of pressure are easiest to distinguish at short angular wavelengths, without taking the shell mass to zero. With vacuum on both sides of the shell, the Gauss constraint and the junction conditions imply the exact normal force balance (Appendix~\ref{app:light})
\begin{equation}
S^{ij}\overline{\mathcal K}_{ij}=0,\qquad
\overline{\mathcal K}_{ij}=\tfrac12(\mathcal K^+_{ij}+\mathcal K^-_{ij}).
\label{eq:normal-balance}
\end{equation}
A normal displacement $\chi$ changes the extrinsic curvature on each side by $D_iD_j\chi$ to leading order in derivatives, where $D_i$ is the covariant derivative on the shell. For $L_\ell\gg1$, the leading terms on the growing branch are therefore
\begin{equation}
S_0^{ij}D_iD_j\chi
=\sigma_0\,\partial_\tau^2\chi+\frac{p_0}{R^2}\Delta_{S^2}\chi\simeq0 .
\label{eq:normal-principal}
\end{equation}
Using $\Delta_{S^2}Y_{\ell m}=-L_\ell Y_{\ell m}$ and $d\tau=\sqrt{f_{\rm s}}\,dt$, with $f_{\rm s}=f_+(R)$, gives
\begin{equation}
\omega^2\simeq-f_{\rm s}\frac{p_0}{\sigma_0}\frac{L_\ell}{R^2},
\qquad
\gamma_\ell\simeq\frac{1}{R}\sqrt{f_{\rm s}\frac{p_0}{\sigma_0}L_\ell}.
\label{eq:principal}
\end{equation}
At an outward crest, $\Delta_{S^2}\chi<0$, so Eq.~\eqref{eq:normal-principal} gives an outward acceleration. The equilibrium pressure $p_0>0$ acts as a negative surface tension~\cite{YangBongaPan2023Membrane}. Increasing $s$ makes the fluid harder to compress but leaves $p_0/\sigma_0$ unchanged at fixed geometry. It therefore cannot eliminate short-wavelength buckling. At $(q,a)=(1/3,4)$, raising $s$ from $0.36$ to $0.64$ reduces the growth rate by $10\%$ at $\ell=2$ but by only $1.5\%$ at $\ell=6$ [Fig.~\ref{fig:spectrum}(b)]. At $s=0.36$ the higher multipoles in Fig.~\ref{fig:spectrum}(a) oscillate faster and decay more slowly, yet their buckling modes grow faster.

To test whether buckling extends to the quadrupole at finite shell mass, we solve Eq.~\eqref{eq:freeeven} rather than extrapolate Eq.~\eqref{eq:principal} to $\ell=2$. At $s=0.36$ we find a growing quadrupole at all 70 points in Fig.~\ref{fig:spectrum}(c), including all 45 radially stable shells. The quadrupole thus grows on both sides of the radial stability boundary. Across the grid $\gamma_2$ decreases with increasing $a$ at fixed $q$, and with increasing $q$ at fixed $a$. The latter trend is consistent with the short-wavelength mechanism, because at fixed $a$ increasing $q$ raises $\beta_-$ and lowers $p_0/\sigma_0$ [Eq.~\eqref{eq:Sigma0p0}].

Making the shell lighter weakens radiative damping without removing the instability. At $a=4$ and $s=0.36$, the limiting values are $\bar w_2=0.26257$ and $\bar\gamma_2=0.23526$. For both $s=0.36$ and $0.64$ the deviations of $M_+\omega_R$ and $M_+\gamma_2$ from their respective limits decrease approximately linearly with $q$ over the range shown [Fig.~\ref{fig:spectrum}(d)]. Since $s_{\mathrm{crit}}\to0.45$ by Eq.~\eqref{eq:radial}, only the shell at $s=0.64$ remains radially stable in this limit. Even there $M_+\gamma_2\to0.21329$. In both cases the number of growth times in one damping time, $\gamma_2/\Gamma_{\rm d}$, diverges [Eq.~\eqref{eq:light-decoupling}].

The growing pole lies off the real axis and does not obstruct the unique monochromatic solution of Sec.~\ref{subsec:zero}. A pulse can excite this pole, however, so even at fixed $\ell$ the forced solution need not be the late-time limit of a causal evolution. Moreover, since $\gamma_\ell$ is unbounded, smooth angular data alone need not give a convergent multipole expansion at positive times. We therefore follow pulses with finitely many multipoles while the perturbations remain small.

\section{Separating sound speed from geometry}
\label{sec:linear}

The complex frequency of a single matter mode cannot by itself separate the sound speed from the geometry, since the oscillation frequency and the damping rate respond to both. We ask how much information a second observable adds at fixed exterior mass, and we answer the question by following families of shells that keep one complex pole fixed while the sound speed varies. The section has two subsections. In the first we hold the quadrupole pole at its reference value, construct a one-parameter family of shells with different sound speeds, and show that the transmission zero moves along the family in the direction opposite to its displacement at fixed geometry, so that one complex pole and one real zero determine the three shell parameters locally. In the second we test the geometry with other partial waves, compare the even and odd quadrupole responses with the even octupole response, and quantify how strongly a second matter resonance constrains the fit.

\subsection{Equal poles and distinct transmission zeros}
\label{subsec:equalpole}

Equation~\eqref{eq:inversion} presupposes that the shell radius and the masses on both sides are known. Suppose instead that only the exterior mass $M_+$ is fixed. The oscillation frequency and damping rate of one matter mode impose two real conditions on the three parameters $(s,q,a)$. At a simple pole $\omega_{\rm d}=\omega_R-i\Gamma_{\rm d}$, these conditions determine $q$ and $a$ locally as functions of $s$ whenever the Jacobian of $(\omega_R,\Gamma_{\rm d})$ with respect to $(q,a)$ is nonsingular.

At the reference geometry, increasing $s$ raises both the oscillation frequency and the damping rate of the quadrupole over the range shown in Fig.~\ref{fig:equalpole}(a). Starting at $s=0.36$, we vary $q$ and $a$ with $s$ to keep both quantities fixed at their values in Eq.~\eqref{eq:wstar}. Table~\ref{tab:family} lists six such shells in the range $q\leq0.60$. The pole residue changes slightly along the family, but in the contribution of a single mode this change is indistinguishable from a change in its unknown complex excitation amplitude.

The transmission zero $w_{\rm z}$ moves to higher frequencies as $s$ increases at fixed geometry, but to lower frequencies at fixed pole [Fig.~\ref{fig:equalpole}(b)]. By Eq.~\eqref{eq:omega-z}, $w_{\rm z}=(\beta_+/a)\sqrt{y_+}$. Along the sequence in Table~\ref{tab:family}, the product of the radius and the proper frequency of complete reflection, $\sqrt{y_+}=R\omega_{\rm z}/\beta_+$, still increases. The increase in radius, however, reduces $\beta_+/a$ enough to reverse the shift seen at infinity. The ratio $\omega_{\rm z}/\omega_R$ is distinct for all six shells and is unchanged by a common redshift.

\begin{table}[tb]
\caption{Radially stable shells with the same complex quadrupole pole $\omega_\star$ of Eq.~\eqref{eq:wstar}. The last two columns give the transmission zero and the quadrupole growth rate.}
\label{tab:family}
\begin{ruledtabular}
\begin{tabular}{ccccc}
$s$ & $q$ & $a$ & $M_+\omega_{\rm z}$ & $M_+\gamma_2$\\
\hline
0.36 & 0.33333 & 4.00000 & 0.26747 & 0.17702\\
0.37 & 0.31793 & 4.28337 & 0.26534 & 0.15719\\
0.40 & 0.32957 & 4.91637 & 0.26252 & 0.11868\\
0.45 & 0.40486 & 5.74692 & 0.26063 & 0.08191\\
0.50 & 0.52860 & 6.45247 & 0.25976 & 0.05844\\
0.51 & 0.56526 & 6.58710 & 0.25966 & 0.05413
\end{tabular}
\end{ruledtabular}
\end{table}

The zero supplies a third constraint, as can be seen by factoring the Jacobian,
\begin{multline}
\det\frac{\partial(\operatorname{Re}w_{\rm d},-\operatorname{Im}w_{\rm d},w_{\rm z})}
{\partial(s,q,a)}\\
=\det\frac{\partial(\operatorname{Re}w_{\rm d},-\operatorname{Im}w_{\rm d})}
{\partial(q,a)}
\left.\frac{dw_{\rm z}}{ds}\right|_{\omega_{\rm d}=\omega_\star}.
\label{eq:jacobian}
\end{multline}
At the six configurations in Table~\ref{tab:family} the first factor is positive, with a minimum of $1.04\times10^{-5}$. The second is negative throughout the sample (Appendix~\ref{app:poles}). Inverse spectral methods often combine several mode frequencies~\cite{TsuiLeungWu2006NeutronStarStructure,VolkelKokkotas2017Reconstructing,Volkel2018InverseSpectrumProblemQuasiStationaryStates,Volkel2019InverseSpectrumProblemNeutronStars,Albuquerque2023AnalogGravityInverse,Albuquerque2024InverseProblemEnergyDependentPotentialsUsingSemi}. Here the nonzero Jacobian implies that, for known $M_+$, one complex pole and one real zero of the same partial wave determine $(s,q,a)$ in a neighborhood of each of the six shells. The sensitivity to $s$ varies considerably. As $s$ increases from $0.36$ to $0.51$, the slope at fixed pole changes from $-0.31$ to $-0.0087$, amplifying the effect of a given error in $w_{\rm z}$ on the inferred $s$.

\begin{figure*}[!t]
\centering
\includegraphics[width=\textwidth]{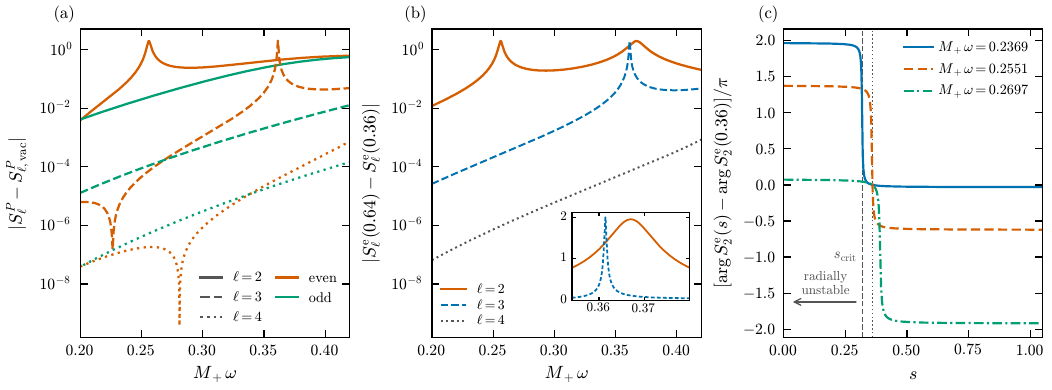}
\caption{Gravitational-wave scattering at $(q,a)=(1/3,4)$.
(a)~Partial-wave differences $|S^P_\ell-S^P_{\ell,\rm vac}|$ between the shell at $s=0.36$ and a Schwarzschild black hole of mass $M_+$ for both parities. Narrow dips occur where the complex amplitudes nearly coincide.
(b)~Change $|S^\rme_\ell(0.64)-S^\rme_\ell(0.36)|$ at fixed geometry. The odd-parity difference vanishes. The inset separates the $\ell=3$ peak at the lower sound speed from the $\ell=2$ peak at the higher sound speed.
(c)~Unwrapped phase change $[\arg S^\rme_2(s)-\arg S^\rme_2(0.36)]/\pi$ at three fixed frequencies near $\operatorname{Re}\omega_\star$. Vertical lines mark the reference value $s=0.36$ (dotted) and the radial stability threshold $s_{\mathrm{crit}}=0.320$ (dashed).}
\label{fig:blind}
\end{figure*}

Figure~\ref{fig:equalpole}(c) compares the transmission spectra of the first and last shells in Table~\ref{tab:family}. Both have an asymmetric Fano line shape~\cite{Laeuger2025ThinShell,Benzaouia2021QNMScatteringMatrix}. The resonant radiation from the shell interferes with the smooth background, producing a transmission maximum just below $\operatorname{Re}\omega_\star$ and complete reflection above it. Where one shell reflects the incident quadrupole completely, the other transmits part of it.

Transmission is also much weaker near the peak for the shell at $s=0.51$, whose interior black hole is smaller; at the common oscillation frequency, the dimensionless frequency $M_-\omega_-=\alpha M_-\omega_R$ drops from $0.197$ to $0.124$, placing the wave further below the interior Zerilli barrier.

Locating the zero from reflected power requires a known incident flux and an accurate measurement of a reflectivity very close to unity. Moreover, the zeros in Fig.~\ref{fig:equalpole}(c) differ by only $0.008/M_+$. A packet with this bandwidth has a characteristic duration of order $125M_+$, more than twenty quadrupole growth times for the reference shell. Resolving the zeros with such a packet would require suppressing the growing mode.

\subsection{Information in other partial waves}
\label{subsec:oddconstraints}

The shell breaks the Schwarzschild relation between the two parities~\cite{Chandrasekhar1975Equations,Chandrasekhar1983BlackHoles,Dolan2008LongWavelength,Laeuger2025ThinShell}. Both parities respond to the change in geometry [Fig.~\ref{fig:blind}(a)]. Only even waves can compress the fluid, so only their scattering amplitudes depend on $s$ [Fig.~\ref{fig:blind}(b)].

At $(q,a)=(1/3,4)$, raising $s$ from $0.36$ to $0.64$ shifts the quadrupole from $M_+\omega_R=0.256$ to $0.367$. Near either frequency the two amplitudes have nearly unit modulus and differ in phase by nearly $\pi$, so their difference approaches the flux-conservation bound of $2$. At fixed $\omega$ the phase of $S_2^\rme$ drops by nearly $2\pi$ as $\omega_R$ sweeps past $\omega$ [Fig.~\ref{fig:blind}(c)].

A change in geometry can produce a similar phase shift. Near an isolated simple pole we write $S^\rme_\ell=S_{\rm bg}+\mathcal A_\ell/(w-w_{\rm d})$. Here $\mathcal A_\ell$ is the residue in $w=M_+\omega$ and $S_{\rm bg}$ is the remaining background amplitude, regular at $w_{\rm d}$ and generally different from $S^\rme_{\ell,\rm vac}$. Varying the shell parameters at fixed real $w$ gives
\begin{equation}
\delta S^\rme_\ell=\delta S_{\rm bg}
+\frac{\delta\mathcal A_\ell}{w-w_{\rm d}}
+\frac{\mathcal A_\ell\,\delta w_{\rm d}}{(w-w_{\rm d})^2}.
\label{eq:pole-variation}
\end{equation}
Only the last term has a double pole. Near a narrow resonance the rapid phase change thus measures primarily the displacement of the pole, irrespective of its origin. Along the family of Table~\ref{tab:family}, $\delta w_{\rm d}=0$ for the quadrupole. The residue and background can still vary, and the transmission zero moves. Its displacement can have little effect on the reflected power since $1-|S^\rme_2|^2=|\Tc^\rme_2|^2$ vanishes quadratically at the zero.

\begin{figure*}[!t]
\centering
\includegraphics[width=\textwidth]{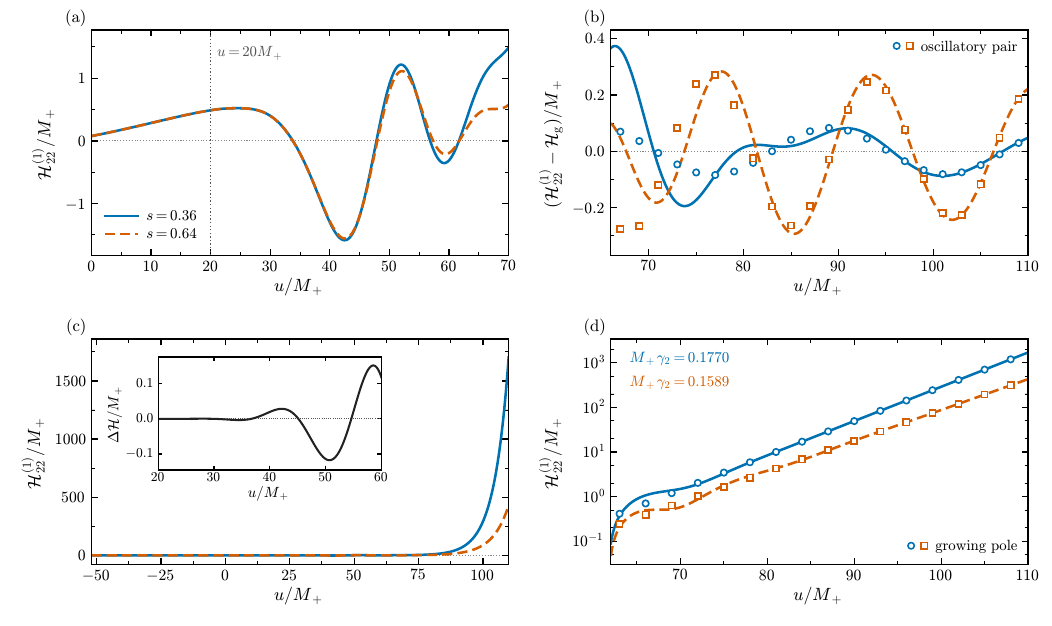}
\caption{Linear quadrupole radiation at future null infinity for $(q,a)=(1/3,4)$. Solid blue curves and open circles denote $s=0.36$, dashed orange curves and open squares $s=0.64$. Curves give the time evolution; symbols give independent predictions from pole residues for the same pulse. (a)~Early waveforms. The vertical line marks the earliest arrival of shell radiation. (b)~Waveforms minus the predicted growth, compared with the oscillatory pair. (c)~Full waveforms, with $\Delta\mathcal H=\mathcal H^{(1)}_{22}(u;0.64)-\mathcal H^{(1)}_{22}(u;0.36)$ in the inset. (d)~Late waveforms compared with the growing pole.}
\label{fig:linear-pulse}
\end{figure*}

A change in geometry that mimics the motion of the even pole also affects the odd quadrupole through its potential and the jump~\eqref{eq:oddjump}, so a second even multipole tests whether the same geometry can reproduce the shift of another matter pole.

For comparison, let $\omega_\ell^{\rm ac}$ denote the acoustic frequency in exterior time for purely tangential motion on a sphere of fixed radius and induced metric. The proper wave number is $\sqrt{L_\ell}/R$, so for $s>0$ Eq.~\eqref{eq:frequencies} gives
\begin{equation}
M_+\omega_\ell^{\rm ac}=\frac{\beta_+}{a}\sqrt{sL_\ell},
\qquad \frac{\omega_3^{\rm ac}}{\omega_2^{\rm ac}}=\sqrt{2}.
\label{eq:acoustic-scale}
\end{equation}
All multipoles would measure the same redshifted sound speed divided by the radius. On a free shell, normal motion changes the area and density of a fluid element. Its coupling to tangential motion depends on $\ell$ even in the light-shell limit [Eq.~\eqref{eq:light-normal}]. At $(q,a)=(1/3,4)$ the ratio of octupole to quadrupole oscillation frequencies falls from $1.41$ to $1.36$ as $s$ increases from $0.36$ to $0.64$ [Fig.~\ref{fig:spectrum}(a)]. The two multipoles also radiate through different curvature barriers.
\clearpage 
Matching both complex pole shifts would in general impose four real conditions on two geometric parameters.

At $s=0.36$ on the reference shell we fit the linear response to an increase in $s$ with one pair $(\delta q,\delta a)$ across $0.20\leq w\leq0.42$ (Appendix~\ref{app:poles}). Separate fits to the two even amplitudes both favor a smaller radius, as Eq.~\eqref{eq:acoustic-scale} suggests for $a=4$. The quadrupole requires a larger decrease in radius, the octupole a larger increase in mass contrast.

For the even quadrupole alone the relative residual is $1.5\%$. With equal channel weights it rises to $3.6\%$ on adding the odd quadrupole and to $13.3\%$ on adding the even octupole instead. In this band the second matter resonance thus constrains the geometric fit more strongly than the odd quadrupole does.

\section{Radiation from the driven shell}
\label{sec:radiation}

The resonances of the previous section distinguish shells through their response to monochromatic waves, but a short incident pulse generically excites both quadrupole modes at once. The pole locations fix the oscillation frequency and the rates of damping and growth. To determine how strongly each mode radiates to infinity we calculate the residues of the response to the pulse and compare them with the waveform evolved in time. The section has two subsections. In the first we evolve the linear quadrupole response of shells with two different sound speeds and show that the pole residues predict both the oscillatory radiation and the growing quadrupole without a fit. In the second we take two shells with the same linear response and different curvature of the pressure law, and we show that a single quadratic surface stress drives the difference in their second-order radiation and can excite buckling at $\ell=4$ even when the incident pulse suppresses the growing quadrupole.

\subsection{Excitation of the quadrupole modes}
\label{subsec:excitation}

To isolate the effect of sound speed, we fix $(q,a)=(1/3,4)$ and send the same even-parity quadrupole packet toward the shells with $s=0.36$ and $0.64$.

For $\mathbf c=(c_1,c_2)^{\mathsf T}$ the real initial data are
\begin{equation}
\begin{aligned}
\Psi^{(1)\rme}_{2,\pm2}(0,r_*)&=c_1F_1(r_*)+c_2F_2(r_*),\\
\partial_t\Psi^{(1)\rme}_{2,\pm2}(0,r_*)&=\partial_{r_*}\Psi^{(1)\rme}_{2,\pm2}(0,r_*),\\
F_{1,2}(r_*)&=M_+b(\xi)\{\cos,\sin\}[\omega_0(r_*-r_{*,0})],
\end{aligned}
\label{eq:packets}
\end{equation}
where $r_{*,0}=40M_+$, $\xi=(r_*-r_{*,0})/(12M_+)$, $\omega_0=\operatorname{Re}\omega_\star$, and $b(\xi)=\exp[1-1/(1-\xi^2)]$ for $|\xi|<1$ ($b=0$ otherwise). The shell and interior are initially unperturbed. Figure~\ref{fig:linear-pulse} uses the cosine packet $\mathbf c=(1,0)^{\mathsf T}$. For these purely even data, Eq.~\eqref{eq:radiative-modes} gives the coefficient of $(\varepsilon/r)\,{}_{-2}Y_{22}$ in the strain at large $r$:
\begin{equation*}
\mathcal H^{(1)}_{22}(u;s)=\sqrt6\,\Psi^{\rme,\infty}_{22}(u;s),\qquad u=t-r_* .
\end{equation*}

The leading edge travels from $r_*=28M_+$ to the shell at $r_*(R)=4M_+$ in $24M_+$. Until $u=20M_+$ the two waveforms coincide, because all the radiation comes from scattering in the common exterior [Fig.~\ref{fig:linear-pulse}(a)].

On the shell, $\sigma^{(1)}_{22}(t;s)$ and $p^{(1)}_{22}(t;s)$ are the $Y_{22}$ coefficients of the first-order perturbations in surface energy density and tangential pressure, with $t$ the common time. As in Sec.~\ref{subsec:zero}, let $\Delta X=X(s)-X(s')$. For $s=0.64$ and $s'=0.36$, Eq.~\eqref{eq:EOSorders} gives
\begin{equation*}
\begin{aligned}
\Delta p^{(1)}_{22}
&=s'\Delta\sigma^{(1)}_{22}+(s-s')\sigma^{(1)}_{22}(t;s)\\
&=0.36\,\Delta\sigma^{(1)}_{22}+0.28\,\sigma^{(1)}_{22}(t;0.64).
\end{aligned}
\end{equation*}
The first term is the pressure response of the reference shell. Since the incident waves cancel and the vacuum potentials are unchanged, the extra pressure in the second term alone drives $\Delta\mathcal H$ [inset of Fig.~\ref{fig:linear-pulse}(c)]. On $20\leq u/M_+\leq60$ the $L^2$ norm of this difference is $7.4\%$ of that of the reference waveform.

We obtain the curves in Fig.~\ref{fig:linear-pulse} by evolving the coupled metric and fluid perturbations in time. Independently, we calculate the residues of the frequency-domain response to the same initial data (Appendix~\ref{app:poles}). The open symbols in (b) and (d) show the contributions of the pair $\omega_{\rm d},-\bar\omega_{\rm d}$ and the pole $i\gamma_2$, respectively:
\begin{equation*}
\mathcal H_{\rm osc}=2\operatorname{Re}\!\left(A_{\rm d}e^{-i\omega_{\rm d}u}\right),
\qquad
\mathcal H_{\rm g}=A_{\rm g}e^{\gamma_2 u}.
\end{equation*}
The residues fix the complex amplitude $A_{\rm d}$ and the real amplitude $A_{\rm g}$ without a fit or time shift. Causality requires $\Delta\mathcal H$, but not each pole term, to vanish for $u<20M_+$.

The shell radiates as it buckles, since even without oscillations the changing quadrupole produces nonzero Bondi news, $\partial_u\mathcal H_{\rm g}=\gamma_2\mathcal H_{\rm g}$. With a common time origin, $A_{\rm g}$ is larger for $s=0.64$, but growth is faster for $s=0.36$. By $u=110M_+$ the waveform at $s=0.36$ is nearly four times as large [Figs.~\ref{fig:linear-pulse}(c) and \ref{fig:linear-pulse}(d)].

Subtracting the predicted growth leaves $B=\mathcal H^{(1)}_{22}-\mathcal H_{\rm g}$ [Fig.~\ref{fig:linear-pulse}(b)]. At fixed carrier frequency the predicted period $2\pi/\omega_R$ shortens from $24.54M_+$ to $17.12M_+$ as $s$ increases. The carrier matches $\omega_R$ only at $s=0.36$, yet the oscillatory envelope $2|A_{\rm d}|e^{-\Gamma_{\rm d}u}$ is larger at $s=0.64$ throughout panel (b). The pulse spans less than one carrier cycle. Its projection onto the mode, rather than the detuning alone, sets the amplitude.

As the prompt response subsides, $\mathcal H_{\rm osc}$ accounts for most of $B$. On $90\leq u/M_+\leq110$ the relative $L^2$ residuals of this prediction are $14\%$ and $5.4\%$ for $s=0.36$ and $0.64$, respectively. Weak damping allows the oscillation to persist, but by the time it dominates $B$ the growing quadrupole already masks it in the full waveform.

\subsection{The \texorpdfstring{$\ell=4$}{l=4} buckling mode at second order}
\label{subsec:mechanism}

The waveform difference in Fig.~\ref{fig:linear-pulse}(c) is driven by a pressure proportional to $s-s'$. Now consider two pressure laws tangent at $\sigma_0$ with different second derivatives. At fixed geometry, slope $s$, and incident pulse, write $\Delta X=X(s_2)-X(s_2')$. All first-order fields coincide, so the pressure difference first appears at second order.

In vacuum $\delta G_{\mu\nu}[h^{(2)}]=-Q_{\mu\nu}$, where $Q_{\mu\nu}$ is the coefficient of $\varepsilon^2$ in $G_{\mu\nu}[g^{(0)}+\varepsilon h^{(1)}]$. With the same first-order gauge and shell identification, subtraction cancels $Q_{\mu\nu}$ and all quadratic geometric and kinematic terms in the junction conditions. Equation~\eqref{eq:EOSorders} gives
\begin{equation}
\Delta p^{(2)}=s\,\Delta\sigma^{(2)}+\Pi,\qquad
\Pi=\frac{\Delta s_2}{2\sigma_0}\big(\sigma^{(1)}\big)^2 .
\label{eq:Pi}
\end{equation}
Thus $\Delta h^{(2)}$ satisfies the homogeneous linearized Einstein equation in each region. The only source is the tangential stress $\Pi(\gamma^{(0)}_{ij}+u_i^{(0)}u_j^{(0)})$ in the linearized junction conditions.

Since $\sigma_0$ is constant on the equilibrium worldtube, $\sigma^{(1)}$ and hence $\Pi$ are gauge invariant. A change of second-order gauge transforms $\Delta h^{(2)}$ by a Lie derivative of the background metric, so the linear master functions of the difference are gauge invariant as well~\cite{GleiserNicasioPricePullin2000,BrizuelaMartinGarciaMenaMarugan2007,BrizuelaMartinGarciaTiglio2009,SpiersPoundWardell2024SecondOrderPRD}. The stress is pure trace on the sphere and drives only even parity. With identical initial data the odd-parity difference vanishes even for mixed-parity incident waves.

For the packet~\eqref{eq:packets}, $Y_{22}^2=\sqrt{5/(14\pi)}\,Y_{44}$ gives
\begin{equation}
\Pi_{44}(t)=\frac{\Delta s_2}{2\sigma_0}\sqrt{\frac{5}{14\pi}}\,\big(\sigma^{(1)}_{22}(t)\big)^2 .
\label{eq:Pi44}
\end{equation}
The axisymmetric products decouple from $(4,\pm4)$. At infinity the quadratic terms in the Bondi transformation cancel. The even-parity master field of the difference then gives $\Delta\mathcal H^{(2)}_{44}=3\sqrt{10}\,\Delta\Psi_{44}^{(2)\rme,\infty}$. Since the difference is linear in $\Pi_{44}$, the full second-order waveform is
\begin{equation}
\Htwo(u;\mathbf c,s_2)\equiv\mathcal H^{(2)}_{44}=C(u;\mathbf c)+s_2D(u;\mathbf c).
\label{eq:affine}
\end{equation}
For a fixed pulse and retarded time,
\begin{equation*}
C=\Htwo(u;\mathbf c,0),\qquad
D=\Htwo(u;\mathbf c,1)-C .
\end{equation*}
Thus $C$ is the complete waveform at $s_2=0$, including the radiation from the moving shell and all bulk sources. For the same incident packet, $D$ is the additional radiation produced by a unit increase in $s_2$. More generally, $\Delta\mathcal H^{(2)}_{44}=\Delta s_2\,D$. We set the free second-order master data to zero and retain the metric perturbations fixed by the constraints (Appendix~\ref{app:second}).

\begin{figure*}[!t]
\centering
\includegraphics[width=\textwidth]{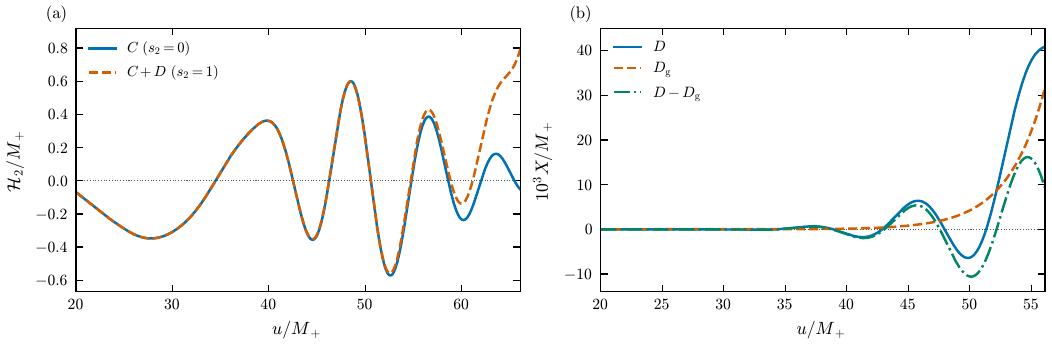}
\caption{Second-order $(4,4)$ radiation at $(q,a,s)=(1/3,4,0.36)$ for a pulse $\cgs$ that suppresses the growing quadrupole. (a)~Waveforms for $s_2=0$ ($C$) and $s_2=1$ ($C+D$) with the same incident pulse. (b)~Expanded view of the difference and its components. Here $X$ denotes $D$, the contribution $D_{\rm g}$ of the growing $\ell=4$ pole [Eq.~\eqref{eq:Dg}], or the remainder $D-D_{\rm g}$.}
\label{fig:material}
\end{figure*}

A growing $(4,4)$ signal can come from the $\ell=4$ instability or from growth of the source itself. If the pulse excites the growing quadrupole, Eq.~\eqref{eq:Pi44} contains a term proportional to $e^{2\gamma_2 t}$. For the reference shell $(q,a,s)=(1/3,4,0.36)$, $2\gamma_2>\gamma_4$.

To separate the two effects we use the linear dependence of $A_{\rm g}$ on the initial data~\cite{Kaminaga2026SourceDependence,DeAmicis2026DynamicalExcitation}. We combine the cosine and sine packets of Eq.~\eqref{eq:packets} so that their contributions to $A_{\rm g}$ cancel. At the same initial energy as the cosine packet in Fig.~\ref{fig:linear-pulse}, this gives $\cgs\simeq(0.905765,0.392990)^{\mathsf T}$ (Appendix~\ref{app:initial}).

For this packet the two waveforms in Fig.~\ref{fig:material}(a) initially track each other. Growth becomes apparent at $s_2=1$ while the waveform at $s_2=0$ remains predominantly oscillatory. To identify the origin of this growth, set $\Delta s_2=1$ in Eq.~\eqref{eq:Pi44}. With $z=-i\omega$, the transfer function from surface pressure to the asymptotic master field has a pole at $z=\gamma_4=0.32755/M_+$ with residue $r_\Pi>0$ (Appendix~\ref{app:pole}). Including the travel time from the shell, its contribution to $D$ is
\begin{equation}
D_{\rm g}(u)=3\sqrt{10}\,r_\Pi\,e^{\gamma_4u}
\int_0^{u+4M_+}\! e^{-\gamma_4 t}\Pi_{44}(t)\,dt
\label{eq:Dg}
\end{equation}
for $u\geq-4M_+$ and zero earlier. The pulse reaches the shell at $t=24M_+$, so $D_{\rm g}$ vanishes until $u=20M_+$.

The same pole contributes to $C$. For $\cgs$ the bulk and surface sources excite it with nearly equal and opposite amplitudes (Appendix~\ref{app:pole}). This explains why the growth is so much more pronounced in $C+D$ than in $C$ [Fig.~\ref{fig:material}(a)]. The near cancellation in $C$ depends on the pulse. In forming $D$, the common bulk source cancels exactly for any choice of the incident pulse.

The full difference $D$ changes sign as it oscillates [Fig.~\ref{fig:material}(b)]. Its growing component accumulates with each oscillation. For the real data~\eqref{eq:packets}, $\sigma^{(1)}_{22}$ changes sign between compression and rarefaction, while its square keeps $\Pi_{44}$ nonnegative. The positive weight in Eq.~\eqref{eq:Dg} then makes $e^{-\gamma_4u}D_{\rm g}(u)$ nondecreasing. Compression and rarefaction thus reinforce each other in driving the $\ell=4$ buckling mode, even when the pulse excites no growing quadrupole.

\section{Discussion and conclusions}
\label{sec:discussion}

In this work, we have studied how a thin fluid shell around a Schwarzschild black hole imprints its equation of state on gravitational-wave scattering and radiation. We find that two shells with the same quadrupole frequency and damping time can reflect gravitational waves completely at different frequencies. The pole depends on the radiation conditions at the horizon and at infinity, whereas the zero is fixed at the shell, where the surface density must oscillate for the emitted wave to cancel the incident disturbance on the horizon side. For $s\geq0$ each even partial wave with $\ell\geq2$ has exactly one positive zero, whose frequency rises with the sound speed at fixed geometry but falls along the sequence of equal poles in Table~\ref{tab:family}. Given $M_+$, this shift breaks the local degeneracy between sound speed, shell mass and radius; the odd quadrupole constrains the geometry independently, and in our band the even octupole is more effective because it supplies a second matter resonance.

A narrow resonance need not yield a long train of visible oscillations. As $q\to0$ the damping rate vanishes linearly with $q$ while the shell still reflects completely at a frequency approaching that of the free oscillation. The negative root of the light-shell dispersion relation gives a finite buckling rate down to $\ell=2$. The equilibrium pressure acts as a negative surface tension, and even a radially stable shell of finite mass can buckle. For the reference shell in Fig.~\ref{fig:linear-pulse} the growing quadrupole masks the oscillation well within one damping time, and for this short pulse the pole residues predict a stronger oscillatory signal at the higher sound speed, although the carrier matches the mode only at the lower one.

Two pressure laws tangent at equilibrium give identical linear fields for the same geometry and incident pulse. At second order the additional surface pressure $\Delta s_2(\sigma^{(1)})^2/(2\sigma_0)$ drives the entire difference in $(4,4)$ strain. For the real packets of Eq.~\eqref{eq:packets}, compression and rarefaction reinforce each other in exciting the $\ell=4$ buckling mode, even when the growing quadrupole is suppressed. The curvature of the pressure law can thus change how strongly a mode radiates without shifting any linear pole or zero.

Joint spectroscopy of poles and zeros could probe compressibility with a single gravitational-wave multipole. Along the sequence in Table~\ref{tab:family}, the fractional separation $(\omega_{\rm z}-\omega_R)/\omega_R$ decreases by a factor of about three as $s$ increases. For a monochromatic source inside the shell, the outgoing amplitude factors into a source integral and the transmission amplitude (Sec.~\ref{subsec:zero}). Varying the source can change the excitation and introduce additional zeros, while the zero fixed by the shell stays in place.

A compact object plunging toward the black hole from inside the shell~\cite{Laeuger2025ThinShell} could supply the broadband excitation needed to probe both frequencies. For a redshifted exterior mass of $10^6M_\odot$, the reference shell's quadrupole oscillation and transmission zero lie at $8.27$ and $8.64\,\mathrm{mHz}$, respectively, in the band of the Laser Interferometer Space Antenna (LISA)~\cite{Colpi2024LISADefinitionStudyReport}. The time scale $(\omega_{\rm z}-\omega_R)^{-1}\simeq87M_+$ spans about 15 quadrupole growth times. Both growth and a finite observation window can fill in a spectral minimum. Computing the causal even-parity quadrupole waveforms for different plunge trajectories would test whether the minimum remains close to the shell zero.

Relativistic models of black holes in dark-matter halos already exhibit fluid oscillations in the emitted waves~\cite{Cardoso2022GravitationalWavesExtremeMassRatioSystemsAstroph,Liang2026RingdownSignaturesDehnenDarkMatterHalosFluidMode}. In an extended distribution, waves emitted at different radii can reach infinity with different phases. A stable layer of finite thickness would allow one to test how these phase differences affect the depth and location of a minimum near a fluid resonance. If the minimum persists, its frequency relative to the fluid mode frequency could help distinguish the effects of compressibility and radial structure on a single gravitational-wave multipole.

\begin{acknowledgments}
This work was supported by the National Natural Science Foundation of China (NSFC) under Grant Nos.~12275106 and 12235019, and by the Shandong Provincial Natural Science Foundation under Grant No.~ZR2024QA032.

We thank the Black Hole Perturbation Toolkit team~\cite{BHPToolkit} for the Mano--Suzuki--Takasugi routines~\cite{MST1996RW,MST1996Teukolsky} and Laeuger \textit{et al.}~\cite{Laeuger2025ThinShell} for sharing their data.
\end{acknowledgments}

\paragraph*{Data Availability.}
\leavevmode\addcontentsline{toc}{section}{Data Availability}%
Our equilibrium parameters, mode spectra, scattering amplitudes, and first- and second-order waveforms are available on request, along with the scripts for symbolic checks, data analysis, and plotting. We will deposit these materials in a public repository upon publication. The Black Hole Perturbation Toolkit~\cite{BHPToolkit} and Laeuger's thin-shell data~\cite{Laeuger2025ThinShellData} are available online.

\paragraph*{AI Use Disclosure.}
\leavevmode\addcontentsline{toc}{section}{AI Use Disclosure}%
\label{sec:ai-use}%
We used OpenAI Codex (including GPT-6.2 Astra and GPT-6.3 Astra) to help with symbolic and numerical calculations, write analysis and plotting scripts, draft the manuscript, and check it against the data. We checked the damping rates of distant shells using scattering phases (Appendix~\ref{app:comparison}) and the waveform $D$ by Laplace inversion (Appendix~\ref{app:convergence}). We designed and directed the study and take full responsibility for the paper.

\appendix

\section{Junction conditions and the transmission determinant}
\label{app:junction}

This appendix supplies the derivations behind the transmission determinant, the current conservation used in Sec.~\ref{subsec:zero}, and the light-shell expansion of Sec.~\ref{subsec:light}. Our aim is to reduce every matching condition to two-by-two matrices whose determinants we can evaluate explicitly. The appendix has five subsections. We first reconstruct the metric amplitudes from the master functions in each parity, including the displacement coefficients that enter the even junction conditions. We next eliminate the shell variables and reduce the four even conditions to two matching conditions, from which the local determinant $\Pell$ follows. We then prove that no nontrivial real-frequency mode is outgoing at infinity and ingoing at the horizon. We next take the limit of vanishing shell mass, obtain the factorization of the free determinant, and derive the radiative width and the reflection residue. We close with the pole derivatives, the Jacobian of Sec.~\ref{subsec:equalpole}, and the numerical methods used for the free modes and the partial-wave fits.

\subsection{Vacuum reconstruction}

For $\ell\geq2$ we use
\begin{equation}
\begin{gathered}
L_\ell=\ell(\ell+1),\qquad \mu_\ell=(\ell-1)(\ell+2)=L_\ell-2,\\
n_\ell=\frac{\mu_\ell}{2},\qquad \mathcal N_\ell=L_\ell\mu_\ell,\\
\Lambda_\ell(r)=\mu_\ell+\frac{6M}{r}=\frac{2(n_\ell r+3M)}{r},
\end{gathered}
\label{eq:multipole-notation}
\end{equation}
with $M=M_\pm$ in $\mathscr M_\pm$.

We follow Martel and Poisson~\cite{MartelPoisson2005}. With indices $a,b$ on the two-dimensional time--radial orbit space and $A,B$ on the unit sphere ($\Omega_{AB}$), the even perturbation $(h_{ab},j_a,K^{\ell m},G)$ and odd perturbation $(h_a,h_2)$ form the gauge-invariant combinations $\tilde h_{ab}=h_{ab}-\nabla_a\varepsilon_b-\nabla_b\varepsilon_a$, $\tilde K=K^{\ell m}+\tfrac12L_\ell G-\tfrac2r\,r^a\varepsilon_a$ ($\varepsilon_a=j_a-\tfrac12r^2\nabla_aG$, $r_a=\nabla_ar$), and $\tilde h_a=h_a-\tfrac12\nabla_ah_2+r^{-1}r_ah_2$. With the orbit-space volume form oriented by $\epsilon^{tr}=-\alpha_\pm$ in the common coordinates $(t,r)$, the master functions are
\begin{align}
\Psi^\rme&=\frac{2r}{L_\ell}\Big[\tilde K+\frac{2}{\Lambda_\ell}\big(r^ar^b\tilde h_{ab}-r\,r^a\nabla_a\tilde K\big)\Big],\\
\Psi^\rmo&=\frac{2r}{\mu_\ell}\,\epsilon^{ab}\Big(\nabla_a\tilde h_b-\frac2r\,r_a\tilde h_b\Big),
\end{align}
with potentials $V^\rmo_\ell=f(L_\ell/r^2-6M/r^3)$ and
\begin{equation}
V^\rme_\ell=\frac{f}{\Lambda_\ell^2}\Big[\mu_\ell^2\Big(\frac{\mu_\ell+2}{r^2}+\frac{6M}{r^3}\Big)+\frac{36M^2}{r^4}\Big(\mu_\ell+\frac{2M}{r}\Big)\Big].
\end{equation}

We next reconstruct the even amplitudes for a displaced surface. Writing $Z=\Psi^\rme$ and the local frequency $\omega_\pm=\alpha_\pm\omega$, we eliminate second derivatives through the radial Zerilli equation
\begin{equation}
Z''=\frac{V^\rme_\ell-\omega_\pm^2}{f^2}Z-\frac{f'}f Z'.
\label{eq:zerillireduce}
\end{equation}
In Regge--Wheeler gauge and common time $t$,
\begin{align}
K&=\frac{n_\ell(n_\ell+1)r^2+3n_\ell Mr+6M^2}{r^2(n_\ell r+3M)}Z+fZ',\label{eq:reconK}\\
H_1&=-i\omega\left(\frac{n_\ell r^2-3n_\ell Mr-3M^2}{rf(n_\ell r+3M)}Z+rZ'\right),\label{eq:reconH1}\\
H&=rK'+\frac{\Lambda_\ell}{2f}\left(\frac{L_\ell Z}{2r}-K\right).
\label{eq:reconH}
\end{align}
Transforming to shell-comoving coordinates with radial generators $f_\pm z_\pm Y_{\ell m}$ (Appendix~A of Ref.~\cite{Pani2009ThinShell}) gives a common proper normal displacement $\chi=\sqrt{f_+}z_+=\sqrt{f_-}z_-$ and the displacement coefficients $E=(2f-rf')/r^2$ and $\mathcal D=f'/r-2f/r^2+f''-(f')^2/(2f)$, yielding Eqs.~\eqref{eq:evenrows}--\eqref{eq:rowgeometry}.

We next turn to the odd matching. In Regge--Wheeler gauge let $h_a=(h_0,h_1)$ in coordinates $(t,r)$, for which the junction conditions give $[h_0]=[\sqrt f\,h_1]=0$, where
\begin{equation}
h_0=\frac{f}{2\alpha_\pm}\partial_r(r\Psi^\rmo),\qquad
h_1=-\frac{i\alpha_\pm\omega r}{2f}\Psi^\rmo .
\end{equation}
Since $\sqrt{f_-}=\alpha\sqrt{f_+}$ at $R$, $\Psi^\rmo$ is continuous for $\omega\ne0$ and $\partial_r\Psi^\rmo_+=\alpha\,\partial_r\Psi^\rmo_-+[(\alpha-1)/R]\Psi^\rmo_-$. Converting to $\partial_{r_*}=(f_\pm/\alpha_\pm)\partial_r$ yields Eq.~\eqref{eq:oddjump}.

\subsection{Reduction to two matching conditions}
\label{app:det}

Use the dimensionless traces $(\zeta,Z')=(Z/R,Z')$ and shell variables $(\chi/R,R\delta\sigma)$, and multiply the last two rows of Eq.~\eqref{eq:evenrows} by $R$. The first and third rows determine the shell variables with determinant $16\pi(\beta_- -\beta_+)$. Eliminating them gives
\begin{equation}
\begin{aligned}
\mathsf B_+\binom{\zeta_+}{Z'_+}&=\mathsf B_-\binom{\zeta_-}{Z'_-},\\
\mathsf B_\pm\binom{\zeta_\pm}{Z'_\pm}
&=\begin{pmatrix}
H-kK\\ R(U_4-2sU_3)+jK
\end{pmatrix}_{\!\pm},
\end{aligned}
\label{eq:reduced}
\end{equation}
where $U_3,U_4$ are the metric terms in Sec.~\ref{subsec:observables} and
\begin{equation}
\begin{aligned}
k&=\frac{\sigma_0+2p_0}{\sigma_0}=\frac{1+\rho}{2\rho},\\
j&=\frac{R^2(\Delta\mathcal D-2s\Delta E)}{2(\beta_--\beta_+)}
=\frac{\beta_++\beta_-}{4}(3+12s-\rho^{-2}).
\end{aligned}
\end{equation}
On either side let $\beta=\beta_\pm$, $m=M_\pm/R$, $\nu=n_\ell+3m$, and $\theta=m/\beta^2$. Substituting Eqs.~\eqref{eq:zerillireduce}--\eqref{eq:reconH} and $\omega_\pm^2 R^2=\beta^2y$ at the shell yields
\begin{equation}
\begin{aligned}
K&=(n_\ell+1-3m\beta^2/\nu)\zeta+\beta^2Z',\\
H&=(n_\ell/\nu-\theta)K+[(n_\ell+1)\theta-y]\zeta,\\
H_1&=-i\omega R(K-\nu\zeta)/\beta^2,\\
RU_3&=\nu[(n_\ell+1)\zeta-K]/\beta,\\
RU_4&=-\beta(1-\theta)H-y(K-\nu\zeta)/\beta .
\end{aligned}
\label{eq:trace-map}
\end{equation}
The determinants on the two sides differ only by their lapse factors,
\begin{equation}
\det\mathsf B_\pm=\beta_\pm\,\Pell(y;s).
\label{eq:B-det}
\end{equation}
For the exterior matrix this gives Eq.~\eqref{eq:local-det} upon restoring the eliminated columns. The minus sign comes from interchanging rows two and three. The factor $R^3$ accounts for the rescaling of $Z$ and of the last two rows.

\subsection{Absence of a real outgoing mode}
\label{app:current}

For real $\omega>0$ and $\Pell\ne0$, taking the determinant of each side of Eq.~\eqref{eq:reduced} with its complex conjugate gives
\begin{equation}
\beta_+\,\operatorname{Im}(\bar Z_+Z'_+)
=\beta_-\,\operatorname{Im}(\bar Z_-Z'_-).
\end{equation}
Since $\partial_{r_*}=\beta_+\beta_\pm\partial_r$ at $R^\pm$, the conserved currents $\operatorname{Im}(\bar Z\partial_{r_*}Z)$ coincide. A purely outgoing wave at infinity and a purely ingoing wave at the horizon have opposite currents unless both vanish.

At $\Pell=0$ the preceding argument would divide by zero. Write $\widetilde{\mathsf B}_\pm$ for the same two maps with independent variables $(K/\nu,\zeta)$ on their respective sides. The map $(\zeta,Z')\mapsto(K/\nu,\zeta)$ has determinant $-\beta^2/\nu\ne0$. Substitution from Eq.~\eqref{eq:trace-map} gives
\begin{multline}
\det(\widetilde{\mathsf B}_+-\widetilde{\mathsf B}_-)\\
=-\frac{n_\ell(n_\ell+1)(\beta_- -\beta_+)^2
(\beta_++\beta_-)(1+3\rho)}{4\rho^3}<0 .
\label{eq:separate-lines}
\end{multline}
Both matrices are singular, yet their difference is invertible. They must each have rank one with distinct ranges. Hence the common vector in Eq.~\eqref{eq:reduced} vanishes. Each trace is a complex multiple of a real null vector and carries zero current. This again excludes nonzero outgoing and horizon amplitudes. The two eliminated variables then vanish as well. Thus the denominator in Eq.~\eqref{eq:Tzero} is nonzero on the entire positive real axis.

The same argument applies to the bilinear Wronskian of any two fields satisfying the homogeneous junction conditions at the same frequency. Taking the determinant of their two columns in Eq.~\eqref{eq:reduced} and using Eq.~\eqref{eq:B-det} gives $\beta_+W_r^+=\beta_-W_r^-$ when $\Pell\ne0$, hence $W_x^+=W_x^-$. At $\Pell=0$ both traces on each face lie in the same one-dimensional kernel, so $W_x^+=W_x^-=0$.

\subsection{The free determinant as the shell mass vanishes}
\label{app:lightdet}

As $q\to0^+$, the two matrices $\mathsf B_\pm$ approach a common matrix. In the free problem the two field columns then factor into this matrix times the outgoing and negative horizon traces. Restoring the same factors as in Eq.~\eqref{eq:local-det}, we obtain
\begin{multline}
\lim_{q\to0^+}\frac{R^3\det\mathsf M}{\beta_- -\beta_+}
=16\pi\beta_+ W_r[Z_{\rm out},Z_{\rm H}]_{\rm vac}\\
{}\times\left.\Pell(y;s)\right|_{\beta_-=\beta_+}.
\label{eq:light-determinant}
\end{multline}
Current conservation excludes a zero of the vacuum Wronskian at the positive real root. At $\omega=i\gamma$, $\gamma>0$, decay at both ends would imply $\int (|\partial_{r_*}Z|^2+(V^\rme_\ell+\gamma^2)|Z|^2)\,dr_*=0$, hence $Z=0$. Thus both roots in Sec.~\ref{subsec:light} are simple zeros of the limiting determinant.

The scaled determinant is analytic in $q$ and $\omega$ near both roots at $q=0$. We take the ingoing Frobenius branch at the horizon. To continue the outgoing solution across the positive real axis in $\omega$, we impose decay along a ray in the upper half of the complex $r$ plane. Near $i\gamma$ the real $r$ axis suffices. At fixed $a,s,\ell$ both zeros persist for small $q>0$. Uniqueness and the symmetry $\omega\mapsto-\bar\omega$ keep the growing root on the imaginary axis.

We now determine how the pole leaves the real axis by expanding about the moving transmission zero $w_{\rm z}(q)=M_+\omega_{\rm z}(q)$. For each basis wave $j$, use $\mathsf B_+$ for $j={\rm in,out}$ and $\mathsf B_-$ for $j={\rm H}$. Define
\begin{equation*}
 \binom{G_j}{\eta_jG_j}=\mathsf B_\pm\binom{\zeta_j}{Z'_j},
 \qquad \mathcal F=\eta_{\rm H}-\eta_{\rm out}.
\end{equation*}
The free-mode condition is $\mathcal F=0$ wherever $G_{\rm H}G_{\rm out}\ne0$. To see that these ratios are regular near $(\bar w_\ell,0)$, use the first row of $\widetilde{\mathsf B}_\pm$ in the variables $(K/\nu,\zeta)$ of Appendix~\ref{app:current},
\begin{equation*}
 \mathbf p_\pm=\big(n_\ell-\nu_\pm(\theta_\pm+k),\,
               (n_\ell+1)\theta_\pm-y\big).
\end{equation*}
In the following expansion $\beta=\beta_+$, and $\theta,\nu,y_+$ are evaluated at $q=0$. The first entry tends to $-(2n_\ell+3)\theta\ne0$. A nonzero real row cannot annihilate a trace carrying nonzero current. Thus each $G_j$ is nonzero at the limiting root.

At $w_{\rm z}$ the second row of each matrix is proportional to its first, with ratio $\eta_{\rm out}$ outside and $\eta_{\rm H}$ inside. Hence
\begin{equation*}
 \det(\widetilde{\mathsf B}_+-\widetilde{\mathsf B}_-)
 =-\mathcal F(w_{\rm z},q)\det\binom{\mathbf p_+}{\mathbf p_-}.
\end{equation*}
Put $\delta=\beta_- -\beta_+=q/(a\beta)+O(q^2)$. Since $k$ and $y$ are common to the two rows, their variations cancel at first order, giving
\begin{equation*}
 \det\binom{\mathbf p_+}{\mathbf p_-}
 =\frac{\delta}{\beta^3}\big[(n_\ell+1)\theta\nu
 +(\nu+3\beta^2)y_+\big]+O(\delta^2).
\end{equation*}
Equation~\eqref{eq:separate-lines} then gives
\begin{equation}
\begin{aligned}
 \mathcal F(w_{\rm z},q)&=\kappa_\ell q+O(q^2),\\
 \kappa_\ell&=\frac{n_\ell(n_\ell+1)(1+3\beta^2)}
 {2a\beta^3[(n_\ell+1)\theta\nu+(\nu+3\beta^2)y_+]}>0 .
\end{aligned}
\label{eq:light-gap}
\end{equation}

The sign of the damping follows from the two radiation conditions. At real $w$, taking the imaginary part of the ratio of the two matched components gives $|G_j|^2\operatorname{Im}\eta_j=\beta_\pm\Pell J_j$ by Eq.~\eqref{eq:B-det}, where $J_j=\operatorname{Im}(\bar\zeta_j Z'_j)$. Differentiating at $(w,q)=(\bar w_\ell,0)$, where $\Pell=0$, gives
\begin{equation}
 \operatorname{Im}\mathcal F_w
 =\beta\,\partial_w\Pell
 \left(\frac{J_{\rm H}}{|G_{\rm H}|^2}
       -\frac{J_{\rm out}}{|G_{\rm out}|^2}\right)<0 .
\label{eq:light-flux}
\end{equation}
Here $\mathcal F_w=\partial_w\mathcal F$ at the limiting root, $\partial_w\Pell>0$, and $J_{\rm H}<0<J_{\rm out}$. Expanding $\mathcal F(w_{\rm d},q)=0$ about $w_{\rm z}(q)$ now yields
\begin{equation}
 w_{\rm d}=w_{\rm z}-\frac{\kappa_\ell q}{\mathcal F_w}+O(q^2),
 \qquad \lambda_\ell=\kappa_\ell\operatorname{Im}\frac{1}{\mathcal F_w}>0 .
\label{eq:light-width}
\end{equation}

For unit incidence, eliminating the transmitted wave from Eq.~\eqref{eq:reduced} gives
\begin{equation}
 \Rc^\rme_\ell=-\frac{G_{\rm in}}{G_{\rm out}}
 +\frac{\beta_+\Pell W_r[Z_{\rm out},Z_{\rm in}]}
 {R G_{\rm out}^2\mathcal F}.
\label{eq:light-reflection}
\end{equation}
At $w_{\rm d}$, Eq.~\eqref{eq:light-width} gives $\Pell=-q\kappa_\ell\,\partial_w\Pell/\mathcal F_w+O(q^2)$, with the derivatives evaluated at $(\bar w_\ell,0)$. The Wronskian is nonzero by Eq.~\eqref{eq:basiswaves}. The reflection residue therefore has a nonzero linear term, as stated in Eq.~\eqref{eq:light-decoupling}.

\subsection{Pole motion and numerical solutions}
\label{app:poles}

At a simple pole let $\mathbf v$ and $\mathbf l^{\mathsf T}$ be right and left null vectors of $\mathsf M$. For $\xi=s,q,a$ the pole derivative and the residue of the forced response are
\begin{equation}
\begin{aligned}
\partial_\xi\omega_{\rm d}&=-\frac{\mathbf l^{\mathsf T}\,(\partial_\xi\mathsf M)\,\mathbf v}
{\mathbf l^{\mathsf T}\,(\partial_\omega\mathsf M)\,\mathbf v},\\
\operatorname*{Res}_{\omega=\omega_{\rm d}}\mathbf X
&=\frac{\mathbf v\,(\mathbf l^{\mathsf T}\mathbf b)}
{\mathbf l^{\mathsf T}\,(\partial_\omega\mathsf M)\,\mathbf v}.
\end{aligned}
\end{equation}
Across Table~\ref{tab:family} the modulus of the reflection residue in $w$ stays within $0.6\%$ of $2M_+\Gamma_{\rm d}$ and its phase changes by $0.07\pi$. We obtain the derivative of $w_{\rm z}$ along the family by solving $d\omega_{\rm d}=0$ for $dq/ds$ and $da/ds$ and differentiating the zero condition~\eqref{eq:local-polynomial}.

We compute the free modes by Chebyshev collocation on compactified radial domains, continuing the exterior coordinate along a complex ray for damped modes. At the largest multipole in Fig.~\ref{fig:spectrum}(b), $\ell=24$, increasing the spectral order from 80 to 120 changes $\gamma_\ell$ by less than $10^{-10}$ in relative terms for both shell masses. At real frequencies we use the Mano--Suzuki--Takasugi method~\cite{MST1996RW,MST1996Teukolsky} as implemented in the Black Hole Perturbation Toolkit~\cite{BHPToolkit}, Chebyshev collocation, and direct radial integration. We used AI tools in the derivations and code development (see \hyperref[sec:ai-use]{AI Use Disclosure}).

For Eq.~\eqref{eq:jacobian} we differentiate $\mathsf M$ analytically in $s$ and by fourth-order centered differences in $w,q,a$. At spectral order 100, halving the step from $10^{-5}$ changes each factor in Eq.~\eqref{eq:jacobian} by less than $10^{-12}$ in relative terms for all six shells. We obtain the same relative agreement by differentiating $\det\mathsf M$ directly at orders 80, 100, and 120 and evaluating the derivative of $w_{\rm z}$ analytically.

We now describe the partial-wave fits. At $(q,a,s)=(1/3,4,0.36)$ we vary the geometry to reproduce the response to $\delta s$ across the band, whereas in Table~\ref{tab:family} we varied it to cancel the shift of one pole. We set $\delta q=x_1\delta s$ and $\delta a=x_2\delta s$ and use the same real pair $(x_1,x_2)$ at all frequencies and for all channels $j=(\ell,P)$. For known, equal incident weights the squared fractional residual is
\begin{equation}
\min_{x_1,x_2\in\mathbb R}
\frac{\sum_j\|\partial_s S_j-x_1\partial_q S_j-x_2\partial_a S_j\|^2}
{\sum_j\|\partial_s S_j\|^2},
\label{eq:band}
\end{equation}
where $\|X\|^2=\int_{0.20}^{0.42}|X(w)|^2\,dw$. Section~\ref{subsec:oddconstraints} gives the square root of Eq.~\eqref{eq:band}. Separate fits to the even quadrupole and octupole give $(x_1,x_2)=(4.84,-35.29)$ and $(10.96,-24.29)$, respectively.

We differentiate Eq.~\eqref{eq:evensystem} analytically in $s$ and use central differences in $q$ and $a$. We subdivide the band around each matter pole. Increasing the Gauss quadrature order per subinterval from 6 to 10 and halving the parameter steps leaves the fitted coefficients and residuals unchanged to the precision quoted.

For an isolated narrow resonance well inside the band, the last term in Eq.~\eqref{eq:pole-variation} dominates $\partial_s S^\rme_\ell$. Putting \mbox{$x=w-\operatorname{Re}w_{\rm d}$} and $g=M_+\Gamma_{\rm d}$, we use \mbox{$\int_{-\infty}^{\infty}dx/(x^2+g^2)^2=\pi/(2g^3)$} to obtain
\begin{equation}
I_\ell\equiv\|\partial_s S^\rme_\ell\|^2
\simeq\frac{\pi|\mathcal A_\ell|^2|\partial_s w_{\rm d}|^2}
{2(M_+\Gamma_{\rm d})^3}.
\label{eq:weight}
\end{equation}
For both $\ell=2$ and 3, about $99\%$ of the full $I_\ell$ comes from $|x|\leq3g$. When the residue is proportional to the width, Eq.~\eqref{eq:weight} weights a given pole displacement inversely with the width. Here $I_3/I_2\simeq8.3$, so the narrower octupole dominates the uniform-frequency norm.

\begin{table*}[t]
\caption{Quadrupole modes for the shells of Table~I of Ref.~\cite{Laeuger2025ThinShell}, with $M_+=1.01M_-$ and $s=0.01$. The complex poles use interior time, $\omega_-=\alpha\omega$. Both amplitude damping rates use exterior time.}
\label{tab:laeuger}
\begin{ruledtabular}
\begin{tabular}{ccccc}
$R/M_-$ & $2M_-\omega_-$, Ref.~\cite{Laeuger2025ThinShell} & $2M_-\omega_-$, this work & $M_+\Gamma_{\rm d}$ & $M_+\Gamma_{\rm N}$\\
\hline
30 & $0.0165117-2.38\times10^{-7}i$ & $0.0165014-7.34\times10^{-9}i$ & $3.71\times10^{-9}$ & $4.63\times10^{-9}$\\
45 & $0.0106592-9.5\times10^{-8}i$ & $0.0106548-2.60\times10^{-9}i$ & $1.31\times10^{-9}$ & $1.53\times10^{-9}$\\
60 & $0.0080346-4.5\times10^{-8}i$ & $0.0080362-1.29\times10^{-9}i$ & $6.51\times10^{-10}$ & $7.33\times10^{-10}$
\end{tabular}
\end{ruledtabular}
\end{table*}

We next describe the excitation by a pulse. For Fig.~\ref{fig:linear-pulse} we evolve the linear system on 330 spectral elements of degree 32 and propagate the field from $r=20M_+$ to $\mathscr I^+$ along outgoing null characteristics, including the initial data outside this radius. For $\varepsilon=10^{-8}$ the dimensionless perturbations monitored at the shell remain below $7\times10^{-4}$ through $t=114M_+$, the last shell time contributing to the figure.

To calculate the excitation independently, we transform the Zerilli function as $\widehat\Psi=\int_0^\infty e^{i\omega t}\Psi\,dt$ above the growing pole. Each basis packet $F_i$ in Eq.~\eqref{eq:packets} gives the radial source $i\omega F_i-\partial_{r_*}F_i$ in Eq.~\eqref{eq:wave}. Writing $\widehat\Psi\sim\widehat Z_\infty(\omega)e^{i\omega r_*}$ at infinity, we obtain
\begin{equation*}
A_j=-i\sqrt6\,\operatorname*{Res}_{\omega=\omega_j}\widehat Z_\infty(\omega),
\qquad \omega_j\in\{\omega_{\rm d},i\gamma_2\}.
\end{equation*}
For real data the pole at $-\bar\omega_{\rm d}$ supplies the complex conjugate of the term at $\omega_{\rm d}$. Unlike the scattering residue $\mathcal A_\ell$ of Sec.~\ref{subsec:oddconstraints}, the residue of $\widehat Z_\infty$ includes the projection of the initial data. For the cosine packet at $s=0.36$ and $0.64$, respectively, $A_{\rm g}/M_+$ is $5.95\times10^{-6}$ and $1.10\times10^{-5}$, while $2|A_{\rm d}|/M_+$ is $0.0937$ and $0.428$.

To test the oscillatory prediction in Fig.~\ref{fig:linear-pulse}(b) we use the relative residual
\begin{equation*}
E_{\rm osc}=\frac{\|B-\mathcal H_{\rm osc}\|_2}{\|B\|_2},
\qquad \|X\|_2^2=\int_{u_1}^{u_2}|X(u)|^2\,du .
\end{equation*}
With the end fixed at $u=110M_+$, moving the start of the comparison in Sec.~\ref{subsec:excitation} from $90M_+$ to $80M_+$ raises $E_{\rm osc}$ to $40\%$ and $13\%$ for $s=0.36$ and $0.64$, respectively. The shorter interval spans less than one cycle at $s=0.36$, too little to measure the damping time.

At late times $B$ is the difference of two much larger quantities. To check its extraction, we propagate the difference of the two exterior fields directly from $R$ with zero initial data. Adding this difference at $\mathscr I^+$ to the waveform for $s=0.36$ extracted via $r=40M_+$ gives a second determination of the waveform for $s=0.64$. For both sound speeds the two extractions of $B$ agree to within $2\times10^{-4}$ in relative $L^2$ norm over $66\leq u/M_+\leq110$.

\section{Damping of distant shells}
\label{app:comparison}

Table~\ref{tab:laeuger} compares our quadrupole poles with those of Ref.~\cite{Laeuger2025ThinShell} in the same interior Schwarzschild time $t_-=t/\alpha$. The oscillation frequencies agree to within $0.063\%$, whereas the reported damping rates exceed ours by factors of $32$--$37$. The small widths can be checked independently from the energy radiated by the oscillating shell and from the phase of a scattered wave.

We begin with the quadrupole radiation from a Newtonian shell. For a shell at $R\gg M$, the physical scale of $\Gamma_{\rm d}$ follows directly from Newtonian fluid mechanics coupled to the quadrupole radiation formula. Consider a spherical fluid shell of mass $m=qM_+$ at radius $R$ around a point mass $M=M_-$, with surface density $\sigma_{\rm N}=m/(4\pi R^2)$ and equilibrium ratio $h_{\rm N}=p_{\rm N}/\sigma_{\rm N}=(M+m/2)/(2R)$.

Here and in Appendix~\ref{app:light} we define the dimensionless displacement amplitudes $U$ and $V$ by
\begin{equation}
\chi=RUY,\qquad \xi^A=V\Omega^{AB}D_BY ,
\label{eq:fluid-displacements}
\end{equation}
where $\chi$ is the proper normal displacement, $\xi^A$ the angular displacement, and $Y$ a scalar spherical harmonic. We suppress the common time dependence. For a real quadrupole harmonic normalized by $\int Y^2\,d\Omega=1$, the Newtonian displacement is $\bm\xi=R(UY\bm e_r+V\bm\nabla_\Omega Y)\cos\omega_{\rm N}t$. Mass conservation gives a fractional density perturbation of amplitude $-2U+6V$. Neglecting nonspherical perturbations of the shell's Newtonian self-gravity, we obtain
\begin{equation}
\setlength{\arraycolsep}{2pt}
\medmuskip=2mu \thickmuskip=3mu
(\omega_{\rm N}R)^2\binom{U}{V}=
\begin{pmatrix}
4s-12h_{\rm N} & -12(s-h_{\rm N})\\
-2(s-h_{\rm N}) & 6s
\end{pmatrix}\binom{U}{V}.
\label{eq:newtonian-mode}
\end{equation}
Along the oscillating eigenmode, the mass quadrupole amplitude $I_2^{\rm N}=\sigma_{\rm N}R^4(2U+6V)$, time-averaged mode energy $E_{\rm mode}=\tfrac12\sigma_{\rm N}R^4\omega_{\rm N}^2(U^2+6V^2)$, and mean quadrupole luminosity $P_{\rm GW}=4\pi\omega_{\rm N}^6 (I_2^{\rm N})^2/75$ determine the amplitude damping rate (half the energy-loss rate),
\begin{equation}
\Gamma_{\rm N}=\frac{P_{\rm GW}}{2E_{\rm mode}}
=\frac{mR^2\omega_{\rm N}^4}{75}\frac{(2U+6V)^2}{U^2+6V^2}.
\label{eq:newtonian-damping}
\end{equation}
In order of increasing radius, $\Gamma_{\rm N}$ exceeds $\Gamma_{\rm d}$ by $25\%$, $17\%$, and $13\%$, consistent with a correction of order $M_+/R$.

We next compare the complex poles with the real-frequency widths. Chebyshev collocation and phase-separated shooting give the same complex poles in Table~\ref{tab:laeuger}. For a separate determination we use real-frequency Mano--Suzuki--Takasugi solutions. The poles are isolated and $|S^\rme_2|$ is nearly unity in their vicinity. We fit $S^\rme_2(w)=e^{i(\theta_0+\theta_1w)}(w-w_0)/(w-w_{\rm d})$ on the real axis, where $\theta_0$ and $\theta_1$ are the intercept and slope of the background phase and $w_0$ is a complex zero of the fitted reflection amplitude. The fit and the half-width at half-maximum of the Wigner time delay $d\arg S^\rme_2/dw$ each recover $M_+\Gamma_{\rm d}$ to within $10^{-5}$ in relative terms.

Before eliminating $Z''$, the coefficient of $Z'$ in the reconstruction of $H$ in Eq.~\eqref{eq:reconH} exceeds that in Eq.~(16a) of Ref.~\cite{Laeuger2025ThinShell} by $6M^2/[r(n_\ell r+3M)]$. Using the latter coefficient reduces the damping rates to $0.59$--$0.85$ of our values, in the opposite direction to the discrepancy in Table~\ref{tab:laeuger}.

\section{Normal motion and fluid oscillations}
\label{app:light}

We first derive the normal force balance of the shell. The induced metric is continuous, so its intrinsic scalar curvature has the same value on both sides. Taking the jump of the contracted Gauss equation in vacuum and writing $\mathcal K=\gamma^{ij}\mathcal K_{ij}$ gives
\begin{equation}
\begin{aligned}
0&=\tfrac12[\mathcal K_{ij}\mathcal K^{ij}-\mathcal K^2]\\
 &=\overline{\mathcal K}^{ij}
 \bigl([\mathcal K_{ij}]-\gamma_{ij}[\mathcal K]\bigr)
 =8\pi\overline{\mathcal K}^{ij}S_{ij},
\end{aligned}
\label{eq:gauss-jump}
\end{equation}
where the last equality follows from Eq.~\eqref{eq:Israel}. Linearizing this normal force balance gives
\begin{equation}
S_0^{ij}\delta\overline{\mathcal K}_{ij}
+\overline{\mathcal K}^{(0)}_{ij}\delta S^{ij}=0 .
\label{eq:normal-linear}
\end{equation}

Choose Gaussian normal coordinates on the background, with $z$ increasing toward the exterior and the shell at $z=0$. Then $\mathcal K_{ij}=-\tfrac12\partial_z\gamma_{ij}$. Displacing the surface to $z=\chi(x^i)$ tilts its normal by $n_i=-D_i\chi$ to first order. Separating the displacement from the metric perturbation $h_{\mu\nu}$ at fixed surface, we obtain on either side
\begin{equation}
\begin{aligned}
\delta_\chi\mathcal K_{ij}
 &=D_iD_j\chi+\chi\,\partial_z\mathcal K_{ij},\\
\delta_h\mathcal K_{ij}
 &=\tfrac12\bigl(D_i h_{zj}+D_j h_{zi}-\partial_z h_{ij}\bigr)\\
 &\quad-\tfrac12 h_{zz}\mathcal K_{ij}.
\end{aligned}
\label{eq:normal-variation}
\end{equation}
The Hessian of $\chi$ cancels in the jump of the extrinsic curvature but survives in the average that enters Eq.~\eqref{eq:normal-linear}.

To compare derivative orders, let $k=\sqrt{L_\ell}/R$ and $\hat\omega=\omega/\sqrt{f_{\rm s}}$. On the growing branch $\hat\omega$ is imaginary with $|\hat\omega|\sim k$. In a local Lorenz gauge the leading vacuum wave operator for the metric is $\partial_z^2-\kappa^2$, with $\kappa=\sqrt{k^2-\hat\omega^2}$. Its decaying Green function is proportional to $e^{-\kappa|z|}/\kappa$. Tilting and shifting the shell produce sources proportional to $D_i\chi\,\delta(z)$ and $\chi\,\delta'(z)$, respectively. In either case the metric amplitude remains of order $k^0$ at fixed displacement~\cite{YangBongaPan2023Membrane}.

The induced metric perturbation $h_{ij}-2\chi\mathcal K_{ij}$ contains no derivatives of $\chi$. In the linearized conservation law $D_i S^{ij}=0$, its first derivatives drive the fluid perturbations. Since $\hat\omega^2-s k^2$ is of order $k^2$ on the growing branch, the mode lies far from the acoustic dispersion relation and $\delta S^{ij}$ is also of order $k^0$. Thus $\delta_h\mathcal K_{ij}$ is at most of order $k$, and only $S_0^{ij}D_iD_j\chi$ contributes at order $k^2$ in Eq.~\eqref{eq:normal-linear}. In the fluid rest frame $S_0^{\tau\tau}=\sigma_0$ and $S_0^{AB}=p_0\Omega^{AB}/R^2$, yielding Eq.~\eqref{eq:normal-principal}.

We next turn to the coupled displacements in the light-shell limit. At fixed displacement the metric sourced by the shell vanishes with $q$. Dropping this $O(q)$ field in the equations of motion gives a second derivation of Eq.~\eqref{eq:light-sign}. Expanding Eq.~\eqref{eq:Sigma0p0} as $M_+\sigma_0=q\sigma_{\rm L}+O(q^2)$ and $M_+p_0=qp_{\rm L}+O(q^2)$ yields
\begin{equation}
\sigma_{\rm L}=\frac{1}{4\pi a^{3/2}\sqrt{a-2}},\qquad
\frac{p_{\rm L}}{\sigma_{\rm L}}=\frac{1}{2(a-2)} .
\label{eq:light-stresses}
\end{equation}
Let $f=f_{\rm s}$ and $h=p_{\rm L}/\sigma_{\rm L}$. We use the amplitudes of Eq.~\eqref{eq:fluid-displacements} with $Y=Y_{\ell m}$. A proper normal displacement $\chi$ changes the areal radius by $\sqrt f\,\chi$, while the angular displacement has divergence $-L_\ell VY$. The fractional change in the area of a fluid element is thus $(2\sqrt f\,U-L_\ell V)Y$. Energy conservation gives, with the harmonic suppressed,
\begin{equation*}
\frac{\delta\sigma}{\sigma_0}=(1+h)(L_\ell V-2\sqrt f\,U).
\end{equation*}
The normal force balance~\eqref{eq:normal-linear} and the tangential Euler equation reduce to
\begin{equation*}
\begin{aligned}
yU&=-h(L_\ell+2)U-2\sqrt f(s-h)\frac{\delta\sigma}{\sigma_0},\\
yV&=2h\sqrt f\,U+\frac{s}{1+h}\frac{\delta\sigma}{\sigma_0}.
\end{aligned}
\end{equation*}
In the normal equation the angular curvature contributes $-hL_\ell U$. Varying the equilibrium balance $f_+'(R)/(2\sqrt f)-2h\sqrt f/R=0$ with radius at fixed $h$ gives the remaining $-2hU$. The factor $s-h$ comes from $\delta(p/\sigma)=(s-h)\delta\sigma/\sigma_0$. In the tangential equation, the term $2h\sqrt f\,U$ comes from the angular gradient of the fractional change in the lapse, $\delta\ln\sqrt{f_+}=2h\sqrt f\,UY$.

Eliminating $\delta\sigma$ between the three equations gives
\begin{equation}
\begin{aligned}
yU&=A_\ell U-2\sqrt f(s-h)(1+h)L_\ell V,\\
yV&=sL_\ell V-2\sqrt f(s-h)U,\\
A_\ell&=4f(1+h)s-h(L_\ell+6-6/a).
\end{aligned}
\label{eq:light-normal}
\end{equation}
The characteristic polynomial is precisely $\Pell(y;s)$ at $\beta_-=\beta_+$. Since $y_-<0\leq sL_\ell$, the second row of Eq.~\eqref{eq:light-normal} would force $V=0$ if $U=0$ on the growing branch. This mode must therefore change the shape of the shell even at $\ell=2$. At large $\ell$, $y_-/L_\ell\to-h$ reproduces Eq.~\eqref{eq:principal}, while $y_+/L_\ell\to s$ gives a sound wave for $s>0$.

As a check on the displacement normalization, take $\ell=2$ and $s=O(1/a)$ at large $a$. To first order in $1/a$, Eq.~\eqref{eq:light-normal} reduces to the Newtonian equations~\eqref{eq:newtonian-mode} in the limit $m/M\to0$, with $h_{\rm N}=1/(2a)$.

\section{Second-order radiation and excitation of the growing mode}
\label{app:second}

This appendix collects the technical steps behind the second-order results of Sec.~\ref{subsec:mechanism}. We formulate the evolution of the difference field as a linear problem with a known quadratic source, and we check it against an independent computation in the frequency domain. The appendix has four subsections. We first reduce the second-order matching conditions at the shell to an interface equation driven by the surface pressure $\Pi_{44}$, and we reconstruct the metric amplitudes on either side at $s_2=0$. We next specify the initial data, relate the asymptotic master variable to the Bondi news through the regularized variable of Nakano and Ioka, and fix the free constants in a common Bondi frame. We then extract the causal contribution of the growing $\ell=4$ pole from the transfer function and compare the surface and bulk excitations for the chosen packet. We close with the numerical scheme, including the spectral elements, the characteristic extraction, and the convergence tests at first and second order.

\subsection{Bulk equations and matching at the shell}

Write $x=r_*$, $x_{\rm s}=r_*(R)$ and let $\mathbf y=(Z_-,\partial_xZ_-,Z_+,\partial_xZ_+)^{\mathsf T}$ denote the two traces on each side of the shell. At $\ell=4$, expressing the left side minus the right side of Eq.~\eqref{eq:reduced} in these traces and dividing the second row by $R$ gives $(\mathsf B_0+\omega^2\mathsf B_2)\mathbf y$. For the difference field $Z=\Delta\Psi_{44}^{(2)\rme}$, Eq.~\eqref{eq:Pi} therefore gives
\begin{equation}
\mathsf B_2\,\partial_t^2\mathbf y=\mathsf B_0\,\mathbf y+\mathbf d_\Pi\,\Pi_{44}(t),\qquad \mathbf d_\Pi=(0,-16\pi)^{\mathsf T}.
\label{eq:interface}
\end{equation}
The pressure enters without time derivatives. The same two matrices propagate the reference solution $C$, but its forcing also involves the perturbed embedding of the shell and the quadratic Einstein tensor on both sides.

We begin with the metric reconstruction at $s_2=0$. Let $Z=\Psi_{44}^{(2)\rme}$ denote the Zerilli--Moncrief function of the second-order metric in Regge--Wheeler gauge. On either side of the shell we use the local Schwarzschild time $t_\pm=t/\alpha_\pm$ and write $s_{\mu\nu}=-Q_{\mu\nu}^{44}$ for the effective Einstein source. In the notation of Ref.~\cite{SpiersPoundWardell2024SecondOrderPRD}, $\mathcal S$ is $f$ times the even source in their Eq.~(189), evaluated on $s_{\mu\nu}$. Thus
\begin{equation}
\left[-\partial_{t_\pm}^2+f\partial_r(f\partial_r)-V_4^\rme\right]Z
=\mathcal S .
\label{eq:sourced}
\end{equation}
The factor $f$ converts the wave operator on the two-dimensional orbit space to the tortoise-coordinate operator. In common time $t$, the right-hand side of Eq.~\eqref{eq:wave} is $\mathcal S/\alpha_\pm^2$.

Write $K_{\rm v}[Z]$ for the right-hand side of Eq.~\eqref{eq:reconK} and $b_4$ for the coefficient of $Z$ inside the parentheses in Eq.~\eqref{eq:reconH1}, both at $\ell=4$. Let $s_{\rm TF}$ multiply $(D_A D_B+10\Omega_{AB})Y_{44}$ in $s_{AB}$. Equation~(193) of Ref.~\cite{SpiersPoundWardell2024SecondOrderPRD} then gives
\begin{equation}
\begin{aligned}
K&=K_{\rm v}[Z]-\frac{r^2}{5\Lambda_4}s_{t_\pm t_\pm},\\
H_2&=rK'+\frac{\Lambda_4}{2f}(10Z/r-K),\\
H_0&=H_2+2s_{\rm TF},\\
h_{t_\pm r}&=\partial_{t_\pm}(b_4 Z+rZ')\\
&\quad+\frac{r^2}{10}\left(s_{t_\pm r}
  -\frac{2r}{f\Lambda_4}\partial_{t_\pm}s_{t_\pm t_\pm}\right).
\end{aligned}
\label{eq:complete-recon}
\end{equation}
Here primes denote $\partial_r$. The metric amplitudes in common time are $h_{tt}=F H_0$, $h_{rr}=H_2/f$, and $h_{tr}=h_{t_\pm r}/\alpha_\pm$.

The one-sided derivatives at $R$ follow from Eq.~\eqref{eq:sourced} and its radial derivative,
\begin{equation}
\begin{aligned}
 f^2 Z''&=(\partial_{t_\pm}^2+V_4^\rme)Z-ff'Z'+\mathcal S,\\
 f^2 Z'''&=(\partial_{t_\pm}^2+V_4^\rme)Z'+(V_4^\rme)'Z\\
 &\quad -(ff')'Z'-3ff'Z''+\mathcal S'.
\end{aligned}
\label{eq:reduce-source}
\end{equation}
At fixed $Z,Z'$ and their time derivatives, the $\mathcal S,\mathcal S'$ terms give contributions $\mathcal S/f$ to $K'$, $r\mathcal S/f$ to $H_0,H_2$, and $(r\mathcal S/f)'+b_4\mathcal S/f$ to $H_0'$. They cancel in $H_2/R-K'$ but enter the induced metric and the pressure condition. These contributions are additional to the explicit $s_{\mu\nu}$ terms in Eq.~\eqref{eq:complete-recon}.

We now construct the comoving junction. We label fluid elements by their angles on the initial sphere and carry these labels along their worldlines, so that $u^A=0$. The product of the two positive-$m$ quadrupoles has even parity in the $(4,4)$ sector. Its angular displacement is a gradient, and no axial generator is required. On each side use the generators
\begin{equation}
X_n^\mu=\left(-\frac{y_n}{F}Y_n,\ f z_n Y_n,\
\frac{w_n}{r^2}\Omega^{AB}D_B Y_n\right),
\end{equation}
where $Y_1=Y_{22}$ and $Y_2=Y_{44}$. The pulled-back surface is at $r=R$ and the metric there has coefficients
\begin{equation}
\begin{aligned}
\bar g^{(1)}&=h^{(1)}+\mathcal L_{X_1}g^{(0)},\\
\bar g^{(2)}&=h^{(2)}+\mathcal L_{X_2}g^{(0)}
  +\mathcal L_{X_1}h^{(1)}+\tfrac12\mathcal L_{X_1}^2g^{(0)} .
\end{aligned}
\end{equation}
At each order set the perturbation of $\gamma_{tt}$ to zero. At first order this clock choice and fluid conservation give, on either side,
\begin{equation}
\begin{aligned}
z_1&=\chi/\sqrt f,\qquad 2\dot y_1=fF'z_1-FH,\\
\frac{6w_1}{R^2}&=K+\frac{2f z_1}{R}+\frac{\sigma^{(1)}_{22}}{\sigma_0+p_0}.
\end{aligned}
\label{eq:first-embedding}
\end{equation}
Here the amplitudes are the first-order quadrupole fields at the shell and the dot denotes $\partial_t$. All generators vanish initially, fixing the integration constant in $y_1$.

We evaluate $\gamma_{ij}=\bar g_{ij}$ and $\mathcal K_{ij}=\bar\Gamma^r_{ij}/\sqrt{\bar g^{rr}}$ on the shell, with $i,j=t,\theta,\varphi$. We use the inner induced metric to evaluate $u^i=\delta^i_t/\sqrt{-\gamma_{tt}}$ in Eq.~\eqref{eq:surface-stress}. Define $\mathcal J_{ij}=[\mathcal K_{ij}-\gamma_{ij}\mathcal K]-8\pi S_{ij}$, where $\mathcal K=\gamma^{ij}\mathcal K_{ij}$ is evaluated on each side.

We use the subscripts $I$ and $\mathrm{Hess}$ for the coefficients of $\Omega_{AB}Y_{44}$ and $D_AD_BY_{44}$, respectively, and $V$ for the coefficient of $D_AY_{44}$ in the $tA$ component. The clock choices and matching conditions are
\begin{equation}
\begin{aligned}
\mathbf R&=\big(\gamma_{tt}^-,\gamma_{tt}^+,[\gamma_I],[\gamma_V],[\gamma_{\rm Hess}],\\
&\hspace{42pt}\mathcal J_{tt},\mathcal J_I,\mathcal J_V,\mathcal J_{\rm Hess}\big)_{44}^{(2)\mathsf T}\\
&=\mathsf A\mathbf y_C+\mathsf U\mathbf a+\mathbf j=0 .
\end{aligned}
\label{eq:nine}
\end{equation}
Here $\mathbf y_C$ is the trace vector for the reference field, and $\mathbf a$ contains $z_2^\pm,y_2^\pm,w_2^\pm$ and $\sigma^{(2)}_{44}$. Setting $\mathbf y_C=\mathbf a=0$ after the reduction~\eqref{eq:reduce-source} leaves $\mathbf j$, including the quadratic pullback, curvature, stress, and inhomogeneous metric terms.

To eliminate $\mathbf a$ we choose the rows of $\mathsf P$ to span the two-dimensional left null space of $\mathsf U$ at generic nonzero frequencies. Matching powers of $\omega$ in $\mathsf P\mathsf U=0$ and $\mathsf P\mathsf A=\mathsf B_0+\omega^2\mathsf B_2$ fixes $\mathsf P$. For the parameters of Sec.~\ref{subsec:mechanism} a quadratic polynomial suffices. Both identities extend to $\omega=0$. In the time domain we obtain
\begin{equation}
\mathsf B_2\partial_t^2\mathbf y_C
=\mathsf B_0\mathbf y_C+\mathsf P(i\partial_t)\mathbf j .
\label{eq:common-interface}
\end{equation}
The one-sided source terms from Eq.~\eqref{eq:reduce-source} contribute
\begin{equation}
\binom{[r\mathcal S/f]}
{\big[\sqrt f\,\big((1-b_4-rg)\mathcal S/f-(r\mathcal S/f)'\big)\big]}
\label{eq:source-face}
\end{equation}
to the last term of Eq.~\eqref{eq:common-interface}, with $g$ as in Eq.~\eqref{eq:rowgeometry}. Changing $s_2$ adds $-8\pi R^2\Pi_{44}$ to the $\mathcal J_I$ row of Eq.~\eqref{eq:nine}. Its projection is precisely $\mathbf d_\Pi\Pi_{44}$ in Eq.~\eqref{eq:interface}.

\subsection{Initial data and radiation at infinity}
\label{app:initial}

For the incident packet~\eqref{eq:packets}, write $F_{\mathbf c}=c_1F_1+c_2F_2$. The initial Killing energy of the $(2,\pm2)$ pair is
\begin{equation*}
E_{\rm in}=\frac{\mathcal N_2\varepsilon^2}{32\pi}
\int_{28M_+}^{52M_+}\!\Big[(\partial_{r_*}F_{\mathbf c})^2+\tfrac12 V^\rme_2 F_{\mathbf c}^2\Big]\,dr_* .
\end{equation*}
For $\cgs$ the condition $A_{\rm g}=0$ fixes $c_2/c_1$ through the residues for the two basis packets (Appendix~\ref{app:poles}). We choose $c_1>0$ and normalize $E_{\rm in}$ to its value for $F_{\mathbf c}=F_1$.

We prescribe $Z=\partial_t Z=0$ on the initial slice. Equation~\eqref{eq:sourced} fixes $\partial_t^2Z=-\mathcal S/\alpha_\pm^2$ there. Substitution of Eq.~\eqref{eq:complete-recon} and its time derivative into $\delta G_{t\mu}[h^{(2)}]+Q_{t\mu}$ gives zero in the $tt$, $tr$ and even $tA$ projections by the first-order vacuum equation. These are the Hamiltonian and momentum constraints in the $(4,4)$ sector. The packet has compact support outside the shell. The shell and its interior therefore start unperturbed.

For the exterior evolution we use the regularized variable of Nakano and Ioka. Throughout this subsection we follow the equation numbering in the preprint version (arXiv:0708.0450v1) of Ref.~\cite{NakanoIoka2007SecondOrder}. In our normalization, their Eqs.~(5.1) and (6.3) give
\begin{multline}
\Psi^{(2)}_{\rm reg}=\partial_t\Psi_{44}^{(2)\rme}+\frac{r^2f_+}{5\Lambda_4}Q^{44}_{tr}\\
-\frac{\sqrt{70}}{126\sqrt\pi}\frac{(r-2M_+)^2}{r}\,\partial_r\Psi^{(1)}_{22}\,\partial_t\partial_r\Psi^{(1)}_{22},
\end{multline}
where $Q^{44}_{tr}$ is the $(4,4)$ coefficient of $Q_{tr}$ defined in Sec.~\ref{subsec:mechanism}. Denoting the two quadratic terms added to $\partial_t Z$ by $P_{\rm reg}$, the initial values of $\Psi^{(2)}_{\rm reg}$ and $\partial_t\Psi^{(2)}_{\rm reg}$ in the exterior are $P_{\rm reg}$ and $\partial_t P_{\rm reg}-\mathcal S$. Applying the wave operator in Eq.~\eqref{eq:sourced} to this variable and using the first-order equation gives the $O(r^{-2})$ source in their Eq.~(6.5). From their Eq.~(7.27) we obtain the $(4,4)$ Bondi news~\cite{NakanoIoka2007SecondOrder,SpiersPoundWardell2024SecondOrderPRD}
\begin{multline}
\partial_u\mathcal H^{(2)}_{44}=3\sqrt{10}\Big\{\Psi^{(2),\infty}_{\rm reg}\\
+\frac{\sqrt{70}}{1512\sqrt\pi}\big[27\Psi\ddot\Psi+24\dot\Psi^2+4M_+\dot\Psi\ddot{\Psi}\,\big]\Big\},
\label{eq:bondi-news}
\end{multline}
with $\Psi\equiv\Psi^{(1),\infty}_{22}$ and dots denoting $\partial_u$. Integrating from $u=-52M_+$ fixes $C$ and $D$ in a common Bondi frame, while the bracketed quadratic terms cancel in $D$.

\subsection{Causal contribution of the growing pole}
\label{app:pole}

Let $z=-i\omega$. The two columns of $\mathsf Y(z)$ give the shell traces $\mathbf y$ of the horizon-ingoing and infinity-outgoing homogeneous solutions, normalized to $e^{zx}$ at the horizon and $e^{-zx}$ at infinity, respectively. With $\mathbf e_2=(0,1)^{\mathsf T}$ selecting the outgoing amplitude, Eq.~\eqref{eq:interface} gives the transfer function from surface pressure to the asymptotic master field,
\begin{equation}
G_\Pi(z)=-\mathbf e_2^{\mathsf T}
[(\mathsf B_0-z^2\mathsf B_2)\mathsf Y(z)]^{-1}\mathbf d_\Pi.
\label{eq:transfer-pi}
\end{equation}
For $\Delta s_2=1$ define $\widetilde\Pi_{44}(z)=\int_0^\infty e^{-zt}\Pi_{44}(t)\,dt$. The outgoing solution carries the time dependence $e^{z(t-x)}=e^{zu}$ at infinity. Converting its master amplitude to the strain coefficient gives
\begin{equation*}
D(u)=3\sqrt{10}\int_{\eta-i\infty}^{\eta+i\infty}
 \frac{dz}{2\pi i}\,e^{zu}G_\Pi(z)\widetilde\Pi_{44}(z),
\end{equation*}
where the line $\operatorname{Re}z=\eta$ lies to the right of all singularities of the integrand. The residue of $G_\Pi$ at $z=\gamma\equiv\gamma_4$ is $r_\Pi=0.0295865M_+$.

To include the volume source in $C$ we first take a particular solution with zero Dirichlet values at the shell. Its normal derivatives drive a homogeneous correction through Eq.~\eqref{eq:common-interface}. Only this correction contains the shell pole.

Choose a nonzero $\bm\lambda$ with $\bm\lambda^{\mathsf T}\mathsf B_{\rm g}\mathsf Y(\gamma)=0$, where $\mathsf B_{\rm g}=\mathsf B_0-\gamma^2\mathsf B_2$. Normalize the two decaying radial solutions $Y_\pm(x)$ at $z=\gamma$ to unity at $x_{\rm s}$ and define
\begin{equation}
\mathcal I[v]=\left(0,\int_{-\infty}^{x_{\rm s}}\!Y_-v\,dx,\,
0,-\int_{x_{\rm s}}^\infty\!Y_+v\,dx\right)^{\mathsf T}.
\end{equation}
Multiplying the sourced equation by $Y_\pm$ and integrating by parts gives the two boundary derivatives of the particular solution with the signs in $\mathcal I$. Put $t_{\rm s}=u+x_{\rm s}$, $\delta x=|x-x_{\rm s}|$, and $\mathbf j_{\rm s}=\mathsf P(i\partial_t)\mathbf j$. For the pole contribution we keep the flight factor $e^{-z\delta x}$ from each source point to the shell and $e^{z x_{\rm s}}$ from the retarded-time origin outside the residue. The inverse transform gives
\begin{equation}
\begin{aligned}
C_{\rm g}(u)&=\frac{3\sqrt{10}\,r_\Pi\,e^{\gamma u}}{\bm\lambda^{\mathsf T}\mathbf d_\Pi}
\,\bm\lambda^{\mathsf T}\Bigg\{
\int_0^{t_{\rm s}} e^{-\gamma t}\mathbf j_{\rm s}(t)\,dt\\
&\quad+\mathsf B_{\rm g}\mathcal I\left[
\int_0^{t_{\rm s}-\delta x}e^{-\gamma t}
\frac{\mathcal S(t,x)}{\alpha_\pm^2}\,dt\right]\Bigg\},
\end{aligned}
\label{eq:causal-pole}
\end{equation}
where integrals with negative upper limits vanish. With only $\mathbf d_\Pi\Pi_{44}$ as forcing this reduces to Eq.~\eqref{eq:Dg}. Keeping the propagation fronts explicit fixes how the pole is separated from terms regular at $z=\gamma$.

To compare the surface and bulk excitations at a common time $t$, we set both upper limits in braces to $t$ and project with $\bm\lambda^{\mathsf T}$. In Regge--Wheeler gauge, for $\cgs$ at $t=60.1M_+$ the magnitude of their sum is less than one thousandth of the bulk contribution. At infinity the two limits differ by the travel time $\delta x$. Evaluating Eq.~\eqref{eq:causal-pole} at $u=56.1M_+$ gives $C_{\rm g}/D_{\rm g}=0.0137$ for $\cgs$ and $-1.18$ for the sine packet. The near cancellation depends on the incident pulse.

\subsection{Evolution and convergence}
\label{app:convergence}

We use Chebyshev--Lobatto elements on $-180\le r_*/M_+\le220$ and eighth-order Dormand--Prince time integration. We evolve the first-order fields on 800 elements of degree 16. On each side of $R$ we recover the first-order radial derivatives from the two master traces and the first-order wave equation, differentiating in time by local degree-14 polynomial fits to 17 samples spaced by $0.025M_+$. We solve Eqs.~\eqref{eq:sourced} and~\eqref{eq:common-interface} on 155 elements of degree 16. From $r=20M_+$ we propagate both orders through the initial packet on an overlapping Cauchy domain with elements of width $M_+$ in $r_*$ and degree 14, extracting the fields at $r=50M_+$. Since $r_*(50M_+)>52M_+$, the initial packet lies entirely inside the extraction sphere. We start the characteristic evolution to $\mathscr I^+$ with vanishing data on $u=-62M_+$ and integrate the quadratic source along each ray only where $t=u+r_*(r)\ge0$. We use a compactified Chebyshev grid of degree 100~\cite{BenedictFieldLau2013AsymptoticWaveforms,FieldLau2015FarField}.

For $\cgs$ we compare waveforms in the relative $L^2$ norm on $20\leq u/M_+\leq56.1$ [Fig.~\ref{fig:material}(b)]. We compute $D$ by evolving the difference field with the pressure source in Eq.~\eqref{eq:interface}. We repeat the evolution on a single Cauchy grid with elements of degree 16 and width $0.5M_+$. An independent calculation uses the inverse Laplace transform of $G_\Pi\widetilde\Pi_{44}$ [Eq.~\eqref{eq:transfer-pi}]. Both calculations reproduce $D$ to within $7\times10^{-6}$.

For $C$ we repeat the evolution of both orders on a single Cauchy grid. With element degree and width $(12,0.8M_+)$ and $(16,0.5M_+)$, the relative differences from the overlapping-grid solution are $5.0\times10^{-4}$ and $2.4\times10^{-4}$, respectively. The two single-grid waveforms differ by $5.3\times10^{-4}$ relative to the finer solution. Increasing the characteristic degree to 140 or starting at $u=-56M_+$ changes $C$ by less than $10^{-9}$.

For an independent calculation of $C$ we differentiate the Dirichlet particular solution through third order in $r$ at the shell and solve the junction conditions for the homogeneous correction. For both this correction and $D$, we taper the forcing smoothly to zero over $72\leq t/M_+\leq77$, beyond the latest shell time $70.1M_+$ in Fig.~\ref{fig:material}. We shift the inversion contour to $\operatorname{Re}z=0.15/M_+$ and restore the residue at $\gamma_4$. The particular contribution to the strain follows by integrating Eq.~\eqref{eq:bondi-news}, including the quadratic terms, from $u=-52M_+$. To it we add $3\sqrt{10}$ times the asymptotic master field of the homogeneous correction. The sum agrees with $C$ to within $1.2\times10^{-4}$. Extending the comparison through $u=66.1M_+$ [Fig.~\ref{fig:material}(a)] gives a relative difference of $1.3\times10^{-3}$.

We also evaluate Eq.~\eqref{eq:causal-pole} by integrating the field equation by parts on $t+|x-x_{\rm s}|\leq t_{\rm s}$. On the finer grid the field and source expressions for $C_{\rm g}$ agree to within $0.07\%$ over $20\leq u/M_+\leq56.1$. For $\varepsilon=10^{-6}$ and $0\leq s_2\leq1$ the fractional density perturbation, displacements, velocities, and metric amplitudes monitored at the shell remain below $10^{-4}$ at first order and $2\times10^{-8}$ at second order through $t=70.1M_+$.

\end{document}